\documentclass{article}

\usepackage{mathtools}
\usepackage[T1]{fontenc} 
\usepackage{fourier} 
\usepackage[english]{babel} 
\usepackage{sectsty} 
\usepackage{enumerate} 
\usepackage{titlesec} 
\usepackage{amsfonts}
\usepackage{mdframed}
\usepackage{cite}
\usepackage{amssymb}
\usepackage{amsthm}
\usepackage{slashed}
\usepackage{gensymb}
\usepackage[bottom]{footmisc} 
\usepackage{mathrsfs}
\usepackage{subcaption}
\usepackage{float}
\usepackage{physics} 
\usepackage{listings}
\usepackage{graphicx}
\usepackage{fancyhdr}
\usepackage[margin=1in]{geometry}
\usepackage{setspace}
\usepackage{multicol}
\usepackage{mdframed}
\usepackage{xcolor}
\usepackage{eucal}
\usepackage{tikz}
	\usetikzlibrary[decorations.pathmorphing, positioning]
\usepackage{tikz-cd}
\usepackage[compat=1.1.0]{tikz-feynman}
\usepackage{mathdots}
\usepackage[sort&compress,numbers]{natbib} 

\newcommand{\ii}{\textrm{i}} 
\newcommand{\ee}{\textrm{e}}

\newcommand{\sfrac}[2]{{\textstyle \frac{#1}{#2}}} 

\newenvironment{eqn}
	{
		\equation 
		\aligned
	}	
	{
		\endaligned
		\endequation
	}

\DeclareDocumentCommand\gradientvec{ g o d() }{ 
	\IfNoValueTF{#1}{
		\IfNoValueTF{#2}{
			\IfNoValueTF{#3}{\vec{\vnabla}}{\fbraces{\lparen}{\rparen}{\vec{\vnabla}}{#3}}
			}
			{\fbraces{\lbrack}{\rbrack}{\vec{\vnabla}}{#2} \IfNoValueTF{#3}{}{(#3)}}
		}
		{\vec{\vnabla} #1 \IfNoValueTF{#2}{}{[#2]} \IfNoValueTF{#3}{}{(#3)}}
	}

\DeclareDocumentCommand\divergencevec{ g o d() }{ 
	\IfNoValueTF{#1}{
		\IfNoValueTF{#2}{
			\IfNoValueTF{#3}{\vec{\vnabla} \vdot}{\vec{\vnabla} \vdot \quantity(#3)}
			}
			{\vec{\vnabla} \vdot \quantity[#2] \IfNoValueTF{#3}{}{(#3)}}
		}
		{\vec{\vnabla} \vdot #1 \IfNoValueTF{#2}{}{[#2]} \IfNoValueTF{#3}{}{(#3)}}
	}

\DeclareDocumentCommand\curlvec{ g o d() }{ 
	\IfNoValueTF{#1}{
		\IfNoValueTF{#2}{
			\IfNoValueTF{#3}{\vec{\vnabla} \cross}{\vec{\vnabla} \cross \quantity(#3)}
			}
			{\vec{\vnabla} \cross \quantity[#2] \IfNoValueTF{#3}{}{(#3)}}
		}
		{\vec{\vnabla} \cross #1 \IfNoValueTF{#2}{}{[#2]} \IfNoValueTF{#3}{}{(#3)}}
	}

\DeclareDocumentCommand\laplacianvec{ g o d() }{ 
	\IfNoValueTF{#1}{
		\IfNoValueTF{#2}{
			\IfNoValueTF{#3}{\vec{\nabla}^2}{\fbraces{\lparen}{\rparen}{\vec{\nabla}^2}{#3}}
			}
			{\fbraces{\lbrack}{\rbrack}{\vec{\nabla}^2}{#2} \IfNoValueTF{#3}{}{(#3)}}
		}
		{\vec{\nabla}^2 #1 \IfNoValueTF{#2}{}{[#2]} \IfNoValueTF{#3}{}{(#3)}}
	}

\DeclareMathAlphabet{\mathpzc}{OT1}{pzc}{m}{it}
\renewcommand{\mathcal}[1]{\CMcal{#1}}
\usepackage{multirow}
\usepackage{authblk}
\usepackage{xr-hyper} 
\usepackage{graphicx}
\usepackage{dcolumn}
\usepackage{bm}
\usepackage{amsmath,amssymb,amsfonts}
\usepackage{mathrsfs}
\usepackage{bbm}
\usepackage{slashed}
\usepackage{verbatim}
\usepackage[T1]{fontenc}
\usepackage[utf8]{inputenc}
\usepackage{hyperref}
\usepackage{ifthen}
\usepackage{forloop}
\usepackage[english]{babel}
\usepackage{mathbbol}
\usepackage[usenames,dvipsnames]{xcolor}
\usepackage[normalem]{ulem}
\usepackage{tabularx, booktabs}
\usepackage{subcaption}

\newcommand{\bea}{\begin{eqnarray}}
\newcommand{\eea}{\end{eqnarray}}
\newcommand{\be}{\begin{equation}}

\definecolor{darkgreen}{rgb}{0,0.4,0}

\graphicspath{{figures/}}

\title{${\cal O}(R^2)$ Contributions to Euclidean Correlation Functions in Quantum Gravity}

\author[1]{Jack Laiho \thanks{jwlaiho@syr.edu}}
\author[2]{Kenny Ratliff \thanks{kratliff@fastmail.com}}

\affil[1]{Department of Physics, Syracuse University, Syracuse, NY 13244}

\affil[2]{Department of Physics, Syracuse University, Syracuse, NY 13244 and Department of Physics, Kenyon College, Gambier, OH 43022}

\begin{document}
\maketitle

\abstract{We calculate Euclidean correlation functions through partial NNLO in the low energy effective theory of gravity, focusing on insertions of ${\cal O}(R^2)$ operators.  We show that all such operator insertions in our correlation functions vanish at this order in pure gravity, but they do not all vanish when one or more minimally coupled scalar fields is added to the theory.  We discuss how lattice gravity calculations, when combined with our results, might be used to determine the coefficient of the $\sqrt{-g}R^2$ operator in the low energy effective theory.}

\normalsize
\section{\label{sec:intro}Introduction}

The formulation of a theory of gravity valid at all scales remains an important unsolved problem.  Despite this, there exists a well-understood low energy effective theory, expressed in terms of propagating gravitons, that is valid at long distances.  This effective theory is nonrenormalizable, so that each order of perturbation theory is accompanied by new unknown low energy constants representing the unknown short-distance physics.  Even so, low orders in perturbation theory typically lead to universal predictions, with Newton's constant $G$ being the only coupling appearing in expressions.  Examples of this include graviton-graviton scattering \cite{Dunbar:1994bn, Donoghue:1999qh}, corrections to Newton's potential \cite{Bjerrum-Bohr:2002gqz}, and our recent calculation of Euclidean correlation functions of geometric observables \cite{Laiho:2025kse}.

The calculation of Euclidean correlation functions, while of some interest in its own right as an example of a non-trivial application of effective field theory, is motivated largely by the prospect of combining it with non-perturbative methods, especially those of lattice field theory.  If a lattice formulation were to provide an underlying ultraviolet(UV)-complete theory of gravity, thus realizing Weinberg's asymptotic safety scenario \cite{Weinberg:1980gg}, then lattice gravity calculations could be used as a tool to compute the low energy constants (LECs) of the effective theory.  This would be analogous to the case where lattice quantum chromodynamics (QCD) \cite{ParticleDataGroup:2024cfk}, formulated in terms of quarks and gluons, is used to compute the LECs of chiral perturbation theory, the low energy effective theory of QCD where the propagating degrees of freedom are the light pseudoscalar mesons \cite{Ananthanarayan:2023gzw}.  If this strategy could also be applied to gravity, it would be useful to know which LECs of the gravitational theory could be obtained, at least in principle, from correlation functions that are accessible to the lattice.

In this work we focus on the same geometric correlation functions that we calculated through next-to-leading order (NLO) in Ref.~\cite{Laiho:2025kse}, namely the curvature-curvature and volume-volume correlation functions.  Working in the pure gravity theory without matter, we showed in \cite{Laiho:2025kse} that through NLO the only coupling appearing is Newton's constant, so that the effective theory leads to universal expressions, up to contact terms at the origin that would be unmeasurable in a lattice calculation.  Here we extend that result through (partial) next-to-next-to-leading order (NNLO) to determine the possible contributions of new low energy constants at this order.  Although a complete NNLO calculation would require a two-loop calculation, the ${\cal O}(R^2)$ operator insertions contribute at this order through one-loop diagrams only.  Thus, the contributions from the higher-curvature ${\cal O}(R^2)$ operators involving new low energy constants can be determined from a one-loop calculation using the machinery already developed in \cite{Laiho:2025kse}.  It turns out that these ${\cal O}(R^2)$ contributions vanish for pure gravity, but they do not vanish once we include one or more minimally coupled scalar fields in the theory, where new dimension six operators involving higher derivative couplings of the scalar fields to gravity also contribute.  In this work we focus on demonstrating this, and we present the expressions through NNLO involving the new LECs when scalar fields are included, omitting the genuinely two-loop contributions needed for a complete determination of the results through NNLO.  The omitted two-loop contributions are shown to involve only Newton's constant, so the expressions presented here fully determine the contributions of all new LECs appearing at NNLO for the curvature and volume correlation functions when we assume the scalar fields are minimally coupled to gravity and that they obey a shift symmetry.

To reiterate, this work is motivated by the possibility of determining unknown LECs from lattice calculations.  It is useful to know which ${\cal O}(R^2)$ LECs appear in our correlation functions and could therefore in principle be determined from the lattice, before embarking on the more difficult two-loop calculation needed for a systematic result through NNLO.  Beyond this, a strong motivation for the calculation presented here is the preliminary result coming from lattice gravity calculations that the correlation functions are not consistent with the expectations from the effective theory at leading non-trivial order \cite{Laiho2026Lattice}.  Although this result indicates that lattice gravity does not recover the universal behavior of the low energy effective theory, it fails to do so in an interesting way.  The power law fall-off of the volume-volume correlation function, while not consistent with the leading order expression, does turn out to be consistent with the power law fall-off that accompanies the first appearance of the coefficient of the $\sqrt{-g}R^2$ operator, suggesting that this coefficient is anomalously large.  Although the standard effective field theory expansion breaks down in this instance, since higher order corrections will contain the large coefficient of the $\sqrt{-g}R^2$ operator raised to higher and higher powers, if we take the expansion parameter $G/x^2$ to be sufficiently small, we can work in a regime where the power counting is restored.  This means taking $x$, the source-sink separation of the correlation function, to very large values.  If we boldly assume that the power law behavior that we find on the lattice can be extrapolated out to very large source-sink separations, then we can use the computed normalization of the lattice correlation function, together with the effective theory results presented here, to obtain the coefficient of the $\sqrt{-g}R^2$ term in the effective action.  This is potentially important, since an $R^2$ term with a large coefficient is an excellent candidate for a theory of inflation \cite{Starobinsky:1980te, German:2023euc, Ketov:2025nkr}, and it would be a strong point in favor of lattice gravity if $R^2$ inflation emerged naturally from it.       

This paper is organized as follows.  In Section~\ref{sec:CoordCorrect} we review the construction
of diffeomorphism-invariant observables and how this leads to coordinate corrections for the scalar curvature and volume operators.  In Section~\ref{sec:Feyn} we review the Feynman rules for the effective theory of gravity that are needed for the present calculation, including rules for operators that first appear at NNLO.  Section~\ref{sec:scalars} presents the result of including scalar fields through NLO for the correlation functions, thus modifying our previous results for pure gravity through this order.  Section~\ref{sec:scalars} also presents a demonstration that the gravitational correction to the scalar mass vanishes at one-loop, contrary to results claimed in the literature.  Section~\ref{sec:partialNNLO} presents the contributions of the ${\cal O}(R^2)$ operators to Euclidean position-space correlation functions at NNLO.  We show that all such contributions vanish in pure gravity (up to contact terms), but they do not all vanish when scalar fields are included.  We also show that additional LECs contribute to this order involving higher derivative couplings of scalar fields to gravity.  Section~\ref{sec:finalResults} summarizes these results, presenting  universal expressions for our correlation functions complete through NLO, as well as all contributions involving new LECs appearing at NNLO.  We conclude in Section~\ref{sec:conclusion}.

\section{\label{sec:CoordCorrect}Relational Observables and Coordinate Corrections}

The definition of gauge-invariant observables in general relativity is a subtle business; we review here a solution to this problem, following the recent development of {\em relational observables} \cite{C_Rovelli_1991, Dittrich_2006, Giddings:2005id, Tambornino:2011vg, Khavkine:2015fwa, Marolf:2015jha, Brunetti:2013maa, Frob:2017lnt, Frob:2021mpb}. The main idea of relational observables is to define a shared ``master'' coordinate system $\mathsf{X}$ to which all other coordinate systems $\mathsf{x}$ refer their observations. These master coordinates are defined to be harmonic with respect to the full metric, $\grad^2 \mathsf{X} = 0$, and are in this sense therefore the ``straightest possible'' coordinates, even when quantum fluctuations of spacetime are taken into account. Two-point functions of relational observables are then functions of the ``master coordinate distance'' between the points at which the relational observables are measured.  For a detailed review, see \cite{Laiho:2025kse}.

We provide here a brief review of the construction of master coordinates (which we denote by $\mathsf{X}$), and how to build diffeomorphim-invariant observables out of them.  The $\mathsf{X}$ are not ``coordinates'' in the usual sense. Rather, each component $\mathsf{X}^\mu$ transforms under diffeomorphisms in precisely the same way as an arbitrary scalar field does, so we refer to these as the {\em coordinate scalars}.  Following \cite{Frob:2017lnt}, we begin from the observation that the background coordinates are harmonic with respect to the background metric, $\bar{\grad}^2 \mathsf{x}^\mu = 0$, where $\bar{\grad}$ denotes the gradient with respect to the background metric. Since we are perturbing about flat space we then define the coordinate scalars to be harmonic with respect to the perturbed (full) metric, and to reduce to the background coordinates when the metric perturbation vanishes. In other words, we define the coordinate scalars to satisfy
%
%
\begin{eqn}
		\label{eq:LaplaceOperator}
			\grad^2 \mathsf{X}^\mu
				&= \frac{1}{\sqrt{-g}} \partial_\alpha 
					\big( \sqrt{-g} g^{\alpha \beta} \partial_\beta \mathsf{X}^\mu \big)=0.
		\end{eqn}
	We may then expand this expression in $\kappa$, where we define
\begin{eqn}
		\label{eq:CoordinateScalarExpansion}
			\mathsf{X}
				&= \sum_{a=0}^\infty \kappa^a \mathsf{X}_a,
		\end{eqn}
and solve for the $\mathsf{X}_a$'s order by order in an expansion $g_{\mu \nu}=\eta_{\mu \nu} + \kappa h_{\mu \nu}$ about the flat metric $\eta_{\mu\nu}$, with $\kappa$ the gravitational coupling, given in terms of Newton's constant by $\kappa = \sqrt{32 \pi G}$.

The ${\cal O}(\kappa^0)$ term in $\grad^2 \mathsf{X}^\mu$ is
		\begin{eqn}
			\grad^2 \mathsf{X}^\mu
				&= \partial_\alpha 
					\big( \eta^{\alpha \beta} \partial_\beta \mathsf{X}_0^\mu \big)+ {\cal O}(\kappa)
									= \bar{\grad}^2 \mathsf{X}_0^\mu + {\cal O}(\kappa).
		\end{eqn}
	Since we impose $\grad^2 \mathsf{X}^\mu = 0$, this term must vanish.  This follows from the fact that we impose $\mathsf{X}_0 = \mathsf{x}$, and the flat background coordinates $\mathsf{x}$ are harmonic with respect to the background metric.

    The first non-trivial order of the expansion of Eq.~(\ref{eq:LaplaceOperator}) starts at ${\cal O}(\kappa)$. When we expand the right-hand side of Eq.~(\ref{eq:LaplaceOperator}) to this order we find one term featuring $\mathsf{X}_1^\mu$, 
 and the rest of the terms feature $\mathsf{X}_0^\mu = \mathsf{x}^\mu$ and various factors of $h_{\mu\nu}$. The $\mathsf{X}_1^\mu$ term reduces to $\bar{\grad}^2 \mathsf{X}_1^\mu$, and (since $\partial_\mu \mathsf{X}_0^\nu = \partial_\mu \mathsf{x}^\nu = \delta^\nu_\mu$) the rest form a linear polynomial in $h_{\mu\nu}$, which we denote $J_1^\mu$. Setting $\grad^2 \mathsf{X}^\mu = 0$ at this order then implies that $\mathsf{X}_1^\mu$ satisfies an equation of the form
		\begin{eqn}
		\label{eq:X1-condition}
			\bar{\grad}^2 \mathsf{X}_1^\mu
				&= J_1^\mu,
		\end{eqn}
	where the expansion in $\kappa$ yields
		\begin{eqn}
		\label{eq:J1-def}
			J_1^\mu
				&= \partial_\alpha h^{\alpha \mu} - \frac{1}{2} \partial^\mu h.
         \end{eqn}
Given a Green function $G(x,x')$ of the flat-space Laplacian $\bar{\grad}^2$, we obtain the explicit solution
		\begin{eqn}
		\label{eq:X1-result}
			\mathsf{X}_1^\mu(x)
				&= \int \dd[d]{x'} G(x,x') J_1^\mu(x').
		\end{eqn}

	Similar logic applies at ${\cal O}(\kappa^2)$. There is one term featuring $\mathsf{X}_2^\mu$ and with every other factor evaluated at ${\cal O}(\kappa^0)$, which term reduces to $\bar{\grad}^2 \mathsf{X}_2^\mu$. There is then a collection of terms featuring $\mathsf{X}_1^\mu$, in each of which one of the other factors is evaluated at ${\cal O}(\kappa)$ and the rest are at ${\cal O}(\kappa^0)$. This collection takes the form of a differential operator linear in $h_{\mu\nu}$ acting on $\mathsf{X}_1^\mu$, which we may denote $K_1 \mathsf{X}_1^\mu$. Finally, there is another collection of terms featuring $\mathsf{X}_0^\mu$, and this collection reduces to a quadratic polynomial in $h_{\mu \nu}$, which we denote $J_2^\mu$, following Ref.~\cite{Frob:2017lnt}. Setting $\grad^2 \mathsf{X}^\mu = 0$ at this order therefore implies that $\mathsf{X}_2^\mu$ satisfies an equation of the form
		\begin{eqn}
		\label{eq:X2-condition}
			\bar{\grad}^2 \mathsf{X}_2^\mu
				&= J_2^\mu + K_1 \mathsf{X}_1^\mu,
		\end{eqn}
	and carrying out the expansion yields
		\begin{eqn}
		\label{eq:J2-K1-def}
			K_1
				&= h^{\alpha \beta} \partial_\alpha \partial_\beta
					+ J_1^\alpha \partial_\alpha,
		&
			J_2^\mu
				&= \frac{1}{2} \bigg( h_{\alpha \beta} \partial^\mu h^{\alpha \beta}
					+ h^{\alpha \mu} \partial_\alpha h \bigg)
					- \partial_\alpha \bigg( h^{\alpha \beta} h {}_\beta {}^\mu \bigg).
		\end{eqn}
	By the same logic as for $\mathsf{X}_1$ we then obtain an explicit solution for $\mathsf{X}_2^\mu$ as
		\begin{eqn}
		\label{eq:X2-result}
			\mathsf{X}_2^\mu(x)
				&= \int \dd[d]{x'} G(x,x') 
					\bigg( J_2^\mu(x') + K_1 \mathsf{X}_1^\mu (x') \bigg),
		\end{eqn}
	again with $G(x,x')$ a Green function of $\bar{\grad}^2$.

As discussed in Ref.~\cite{Frob:2021ore}, a tensor can be invariantized using the following expression
\begin{eqn}\label{eq:invariantized-operator}
			\mathcal{C} {}^\mu {}_\nu (X)
				&= \pdv{\mathsf{X}^\mu}{x^\alpha} \big( \mathsf{x}(X) \big)
					\pdv{\mathsf{x}^\beta}{x^\nu} \big( X \big)
					C {}^\alpha {}_\beta
						\big( \mathsf{x}(X) \big),
		\end{eqn}
where we use the standard notation of denoting an invariantized version of a tensor in italics.  More complicated tensors with additional upper or lower indices generalize straightforwardly from this expression.  

We consider a scalar field as our first example of an invariantized operator.  As there are no indices, we have only to re-express the coordinates of the scalar field in terms of the coordinate scalars.
As demonstrated in \cite{Frob:2017lnt}, the background coordinates can be expressed in terms of the coordinate scalars
\begin{eqn}
		\label{eq:BackgroundCoordsOfScalars-2nd-order}
			\mathsf{x}^\mu(X)
				&= X^\mu - \kappa \mathsf{X}_1^\mu (X)
					+ \kappa^2 \Bigg( 
						\mathsf{X}_1^\alpha (X)
							\pdv{\mathsf{X}_1^\mu}{x^\alpha} (X)
						- \mathsf{X}_2^\mu(X) \Bigg)
					+ {\cal O}(\kappa^3).
		\end{eqn}
  Inserting Eq.~(\ref{eq:BackgroundCoordsOfScalars-2nd-order}) for the background coordinates of the scalar field and expanding in $\kappa$ leads to
\begin{eqn}
		\label{eq:invariantized-scalar-expansion}
			\Phi(X)
				&= \phi \Bigg(
					X - \kappa \mathsf{X}_1 (X) + 
						\kappa^2 \Bigg[
							\mathsf{X}_1^\alpha(X) 
								\pdv{\mathsf{X}_1}{x^\alpha} (X)
							- \mathsf{X}_2(X)
						\Bigg]
					 \Bigg)
					+ {\cal O}(\kappa^3)
		\\
				&= \phi
					- \kappa \mathsf{X}_1^\alpha \pdv{\phi}{x^\alpha}
					+ \kappa^2 \Bigg(
							\frac{1}{2} \mathsf{X}_1^\alpha
								\mathsf{X}_1^\beta
								\pdv[2]{\phi}{x^\alpha}{x^\beta}
							+ \mathsf{X}_1^\alpha
								\pdv{\mathsf{X}_1^\beta}{x^\alpha}
								\pdv{\phi}{x^\beta}
							- \mathsf{X}_2^\alpha \pdv{\phi}{x^\alpha}
						\Bigg)
					+ {\cal O}(\kappa^3),
		\end{eqn}
Since the scalar curvature $R$ transforms as a scalar, its coordinate corrections are the same as those above.  Expanding $R$ in powers of $\kappa$ and including the same coordinate corrections as for a scalar field leads to the expression for the invariantized curvature scalar \cite{Laiho:2025kse}
		\begin{eqn}
            \label{eq:RwCoordinateCorrections}
			\mathcal{R}
				&=  \kappa R_1
					+ \kappa^2 \bigg( R_2 - \mathsf{X}_1^\alpha \partial_\alpha R_1 \bigg)
                    + \kappa^3 \bigg( R_3 - \mathsf{X}_1^\alpha \partial_\alpha R_2 + \sfrac{1}{2} 
						\mathsf{X}_1^\alpha \mathsf{X}_1^\beta 
							\partial_\alpha \partial_\beta R_1
						+ \mathsf{X}_1^\alpha \partial_\alpha \mathsf{X}_1^\beta
							\partial_\beta R_1
						- \mathsf{X}_2^\alpha \partial_\alpha R_1 \bigg)
					+ {\cal O}(\kappa^4),
		\end{eqn}
	where
		\begin{eqn} \label{eq:R_1,2}
				R_1
					&= \partial_\mu \partial_\nu h^{\mu \nu}
						- \partial^2 h,
			\\
				R_2
					&= h^{\mu \nu} \partial_\mu \partial_\nu h
						- \frac{1}{4} \partial_\mu h \partial^\mu h
						- \partial_\mu h^{\mu \nu} \partial_\rho h {}_\nu {}^\rho
						+ \partial^\mu h \partial_\nu h {}_\mu {}^\nu
						- 2 h^{\mu \nu} \partial_\nu \partial_\rho h {}_\mu {}^\rho
			\\
					&\hspace{1cm}
						+ h^{\mu \nu} \partial^2 h_{\mu \nu}
						- \frac{1}{2} \partial_\nu h_{\mu \rho} \partial^\rho h^{\mu \nu}
						+ \frac{3}{4} \partial_\rho h_{\mu \nu} \partial^\rho h^{\mu \nu},
			\\
			R_3
				&= - \sfrac{3}{4} h^{\mu \nu} \partial_\mu h^{\alpha \beta} 
						\partial_\nu h_{\alpha \beta}
					+ \sfrac{1}{4} h^{\mu \nu} \partial_\mu h \partial_\nu h
					- h^{\mu \nu} \partial_\mu h \partial_\alpha h {}_\nu {}^\alpha
					- h^{\mu \nu} \partial_\mu h {}_\nu {}^\alpha \partial_\alpha h
					- h^{\mu \nu} h {}_\mu {}^\alpha \partial_\nu \partial_\alpha h
		\\
				&\hspace{1cm}
					+ \sfrac{1}{2} h^{\mu \nu} \partial_\alpha h_{\mu \nu} \partial^\alpha h
					+ h^{\mu \nu} \partial_\alpha h {}_\mu {}^\alpha 
						\partial_\beta h {}_\nu {}^\beta
					+ 2 h^{\mu \nu} \partial_\nu h {}_\mu {}^\alpha 
						\partial_\beta h {}_\alpha {}^\beta
					- h^{\mu \nu} \partial_\alpha h_{\mu \nu} \partial_\beta h^{\alpha \beta}
					+ h^{\mu \nu} h^{\alpha \beta} \partial_\mu \partial_\alpha h_{\nu \beta}
		\\
				&\hspace{1cm}
					- h^{\mu \nu} h^{\alpha \beta} \partial_\alpha \partial_\beta h_{\mu \nu}
					+ 2 h^{\mu \nu} h {}_\mu {}^\alpha \partial_\alpha \partial_\beta 
						h {}_\nu {}^\beta
					- h^{\mu \nu} h {}_\mu {}^\alpha \partial^2 h_{\nu \alpha}
					 + h^{\mu \nu} \partial_\nu h {}_\alpha {}^\beta 
					 	\partial_\beta h {}_\mu {}^\alpha
					+ \sfrac{1}{2} h^{\mu \nu} \partial_\alpha h {}_\mu {}^\beta
						 \partial_\beta h {}_\nu {}^\alpha
		\\
				&\hspace{1cm}
					- \sfrac{3}{2} h^{\mu \nu} \partial_\alpha h_{\mu \beta}
						\partial^\alpha h {}_\nu {}^\beta.
		\end{eqn}

For our purposes we must also consider the invariantized metric tensor.  From Eq.~(\ref{eq:invariantized-operator}), the invariantized metric tensor and its inverse are given by
\begin{eqn}
		\label{eq:invariant-met-metinv-def}
			\mathcal{G}_{\mu \nu} (X)
				&= \pdv{\mathsf{x}^\alpha}{x^\mu} (X)
					\pdv{\mathsf{x}^\beta}{x^\nu} (X)
					g_{\alpha \beta} \big( \mathsf{x} (X) \big),
		&
			\mathcal{G}^{\mu \nu}(X)
				&= \pdv{\mathsf{X}^\mu}{x^\alpha} \big( \mathsf{x}(X) \big)
					\pdv{\mathsf{X}^\nu}{x^\beta} \big( \mathsf{x}(X) \big)
					g^{\alpha \beta} \big( \mathsf{x}(X) \big),
		\end{eqn}
We organize the results by defining
		\begin{eqn}
		\label{eq:invariant-metric-expansion-def}
			\mathcal{G}_{\mu \nu}
				&\equiv \sum_a \kappa^a \mathcal{G}^a_{\mu \nu},
		&
			\mathcal{G}^{\mu \nu}
				&\equiv \sum_a \kappa^a \mathcal{G}_a^{\mu \nu},
		\end{eqn}
	in terms of which one finds at zeroth order
		\begin{eqn}
			\mathcal{G}^0_{\mu \nu}
				&= \eta_{\mu \nu},
		&
			\mathcal{G}_0^{\mu \nu}
				&= \eta^{\mu \nu};
		\end{eqn}
	at first order
		\begin{eqn}
			\mathcal{G}^1_{\mu \nu}
				&= h_{\mu \nu}
					- \pdv{\mathsf{X}_{1\nu}}{x^\mu}
					- \pdv{\mathsf{X}_{1\mu}}{x^\nu},
		&
			\mathcal{G}^{\mu \nu}_1
				&= - \Bigg( h^{\mu \nu}
					- \pdv{\mathsf{X}_1^\nu}{x_\mu}
					- \pdv{\mathsf{X}_1^\mu}{x_\nu} \Bigg);
		\end{eqn}
	and at second order
		\begin{eqn}
		\label{eq:invariant-metric-second-order}
			\mathcal{G}^2_{\mu \nu}
				&= 
					\Bigg\{ 
						\pdv{\mathsf{X}_1^\sigma}{x^\mu} 
							\pdv{\mathsf{X}_{1 \nu}}{x^\sigma}
						+ \pdv{\mathsf{X}_1^\sigma}{x^\nu}
							\pdv{\mathsf{X}_{1 \mu}}{x^\sigma}
						+ \mathsf{X}_1^\sigma
							\pdv[2]{\mathsf{X}_{1 \nu}}{x^\sigma}{x^\mu}
						+ \mathsf{X}_1^\sigma
							\pdv[2]{\mathsf{X}_{1 \mu}}{x^\sigma}{x^\nu}
						+ \pdv{\mathsf{X}_1^\sigma}{x^\mu} 
							\pdv{\mathsf{X}_{1 \sigma}}{x^\nu} 
					\Bigg\}
		\\
				&\hspace{5cm}
					- \Bigg\{ 
						\pdv{\mathsf{X}_{2 \nu}}{x^\mu}
						+ \pdv{\mathsf{X}_{2 \mu}}{x^\nu}
					\Bigg\}
					- \Bigg\{
						\mathsf{X}_1^\sigma \pdv{h_{\mu \nu}}{x^\sigma}
						+ h_{\mu \sigma} \pdv{\mathsf{X}_1^\sigma}{x^\nu}
						+ h_{\sigma \nu} \pdv{\mathsf{X}_1^\sigma}{x^\mu}
					\Bigg\},
		\\
			\mathcal{G}_2^{\mu \nu}
				&= 
					\Bigg\{
						\pdv{\mathsf{X}_1^\mu}{x^\sigma}
							\pdv{\mathsf{X}_1^\nu}{x_\sigma}
						- \mathsf{X}_1^\sigma
							\pdv[2]{\mathsf{X}_1^\nu}{x^\sigma}{x_\mu}
						- \mathsf{X}_1^\sigma
							\pdv[2]{\mathsf{X}_1^\mu}{x^\sigma}{x_\nu}
					\Bigg\}
					+ \Bigg\{
						\pdv{\mathsf{X}_2^\nu}{x_\mu}
						+ \pdv{\mathsf{X}_2^\mu}{x_\nu}
					\Bigg\}
		\\
				&\hspace{5cm}
					+ \Bigg\{
						h^{\mu \sigma} h {}_\sigma {}^\nu
						+ \mathsf{X}_1^\sigma \pdv{h^{\mu \nu}}{x^\sigma}
						- h^{\mu \sigma} \pdv{\mathsf{X}_1^\nu}{x^\sigma}
						- h^{\sigma \nu} \pdv{\mathsf{X}_1^\mu}{x^\sigma}
					\Bigg\},
		\end{eqn}
where we use brackets to separate distinct classes of terms (those quadratic in $\mathsf{X}_1$, those linear in $\mathsf{X}_2$, and those containing at least one factor of $h$).

Starting from the definition of the scalar curvature $R$ in terms of the metric tensor and its derivatives, we may use the invariantized metric and its inverse to construct the invariantized curvature scalar $\mathcal{R}$, finding the same result quoted in Eq.~(\ref{eq:RwCoordinateCorrections}).  This consistency, demonstrated in \cite{Laiho:2025kse}, is a good check of the formalism.

For our volume correlators we also require the invariantized volume factor, which can be derived from our expressions for the invariantized metric.  This leads to \cite{Laiho:2025kse}
\begin{eqn}
		\label{eq:invar-volume-expansion}
			\sqrt{ - \det \mathcal{G}}
				&= 1 + \kappa \bigg( \sfrac{1}{2} h - \partial_\mu \mathsf{X}_1^\mu \bigg)
					+ \kappa^2 \bigg(
						\sfrac{1}{2} \partial_\mu \mathsf{X}_1^\mu \partial_\nu \mathsf{X}_1^\nu
						+ \mathsf{X}_1^\mu \partial_\mu \partial_\nu \mathsf{X}_1^\nu
						+ \sfrac{1}{2} \partial_\mu \mathsf{X}_{1\nu} \partial^\nu \mathsf{X}_1^\mu
						- \partial_\mu \mathsf{X}_2^\mu
		\\
				&\hspace{7cm}
						- \sfrac{1}{2} \mathsf{X}_1^\mu \partial_\mu h
						- \sfrac{1}{2} h \partial_\mu \mathsf{X}_1^\mu
						+ \sfrac{1}{8} h^2
						- \sfrac{1}{4} h_{\mu \nu} h^{\mu \nu}
					\bigg)
					+ {\cal O}(\kappa^3).
		\end{eqn}

\section{\label{sec:Feyn} Feynman Rules}

In this section we review the formulation of the low-energy effective theory of gravity, including a real, minimally coupled scalar field.  As an effective theory, an infinite number of terms are required to define the gravitational action, including new low energy constants appearing at each order of perturbation theory.  In \cite{, Laiho:2025kse} we showed that through next-to-leading (NLO) order the correlation functions we considered are universal and can be expressed entirely in terms of Newton's constant.  In this work we go beyond the leading universal contributions, working to an order where the contributions from the ${\cal O}(R^2)$ terms in the action first appear in expressions for the position-space correlation functions that do not vanish away from the origin.  Terms of ${\cal O}(R^2)$ first appear at one-loop in these correlation functions, so a systematic calculation through this order would require the two-loop insertions of the Einstein-Hilbert action.  We compute the one-loop ${\cal O}(R^2)$ insertions through this order but not the two-loop contributions.  The full two-loop calculation would be quite challenging, and it is beyond the scope of the current work.  

It turns out that to get a non-zero contribution from one-loop insertions of the ${\cal O}(R^2)$ operators to our correlation functions, we require the introduction of one or more scalar fields, since these insertions vanish in pure gravity.  We consider massless scalar fields, since the only set of fundamental scalar fields in the Standard Model are those associated with the complex doublet of the Higgs sector, and the Higgs mass is much, much smaller than the Planck scale.
In the massless limit, the action for a minimally coupled scalar field has a shift symmetry.  We assume this shift symmetry holds to all orders in the effective theory.  To the order that we work, there are additional, shift-symmetric ${\cal O}(p^4)$ scalar field operators that must be taken into account, which come with their own undetermined coefficients.

To complete our calculation to the desired order, we need to consider the effective action through ${\cal O}(R^3)$ in the gravitational terms, and through ${\cal O}(p^4)$ in the gravitational scalar-field interactions.  We write the action for the effective theory as
		\begin{eqn}
			S
				&= S_\text{EH} + S_\text{gf} + S_\text{gh} + S_{M, p^2} + S_{R^2} + S_{R^3} +S_{M, p^4},
		\end{eqn}
and we specify each of these contributions to the action in turn.  The Einstein-Hilbert action is
		\begin{eqn}
			S_\text{EH}
				&= - \frac{2}{\kappa^2} \int \textrm{d}^dx \sqrt{-g} R.
		\end{eqn}
As in Sect.~\ref{sec:CoordCorrect}, we expand the metric $g_{\mu \nu}=\eta_{\mu\nu} + \kappa h_{\mu\nu}$ about flat space, with $\eta_{\mu\nu}$ the Minkowski metric, and with $\kappa$ related to Newton's constant by $\kappa^2=32\pi G$.

The choice of gauge and the ghost action are determined by the gauge-fixing function $F$.  We work in a generalized harmonic (de Donder) gauge, with gauge-fixing function
		\begin{eqn}
			F_\mu
				&= \partial^\nu h_{\mu \nu}
					- \frac{1 + \beta}{d} \partial_\mu h,
		\end{eqn}
where $\beta$ is an arbitrary parameter, in terms of which the linearized harmonic gauge can be obtained by setting $\beta=\frac{d}{2}-1$.  The gauge-fixing action is then
    \begin{eqn}
			{\cal S}_\text{gf}
				&= \frac{1}{2 \alpha}\int \textrm{d}^dx 
					\Bigg( \partial_\nu h^{\mu \nu} - \frac{1 + \beta}{d} \partial^\mu h \Bigg)
					\Bigg( \partial^\lambda h_{\mu \lambda} - \frac{1 + \beta}{d} \partial_\mu h \Bigg),
		\end{eqn}
with $\alpha$ another arbitrary gauge parameter.  Coordinate transformations $x^\mu \rightarrow x'^\mu= x^\mu - \xi^\mu(x)$ lead to a transformation of the metric
\bea  h_{\mu\nu} \rightarrow h'_{\mu\nu}=h_{\mu\nu} + \partial_\mu \xi_\nu + \partial_\nu \xi_\mu +\kappa\big(\xi^\rho\partial_\rho h_{\mu\nu} + h_{\rho\nu}\partial_\mu \xi^\rho +h_{\rho\mu}\partial_\nu \xi^\rho \big).
\eea
The Fadeev-Popov gauge-fixing procedure then leads to ghost degrees of freedom in the action, which can be obtained by a functional derivative of the gauge fixing function $F$ with respect to $\xi$.  For our choice of gauge, the ghost action is
    \begin{eqn} \label{eq:ghost_lagrangian}
			{\cal S}_\text{gh}
				&= \int \textrm{d}^dx \Bigg\{ \bar{c}^\mu \partial^2 c_\mu
					+ \Bigg( 1 - \frac{2(1 + \beta)}{d} \Bigg) 
						\bar{c}^\mu \partial_\mu \partial^\nu c_\nu + \kappa \Bigg[
						\Bigg( 1 - \frac{2 (1 + \beta)}{d} \Bigg) 
							\bar{c}^\mu h_{\nu \rho} \partial^\rho \partial_\mu c^\nu
						- \frac{1 + \beta}{d} 
							\big( \bar{c}^\mu \partial_\mu c^\nu \partial_\nu h
								+ \bar{c}^\mu c^\nu \partial_\mu \partial_\nu h \big)
                    \\
				&\hspace{2cm}
						- \frac{2(1 + \beta)}{d} 
							\bar{c}^\mu \partial_\mu h_{\nu \rho} \partial^\rho c^\nu		
						+ \bar{c}^\mu \partial_\mu c^\nu \partial_\rho {h_\nu}^\rho
						+ \bar{c}^\mu c^\nu \partial_\nu \partial_\rho {h_\nu}^\rho
						+ \bar{c}^\mu h_{\mu \nu} \partial^2 c^\nu
						+ \bar{c}^\mu \partial_\nu h_{\mu \rho} \partial^\rho c^\nu
                    \\
				&\hspace{2cm}
						+ \bar{c}^\mu \partial_\rho h_{\mu \nu} \partial^\rho c^\nu
					\Bigg] \Bigg\},
		\end{eqn}
where the first two terms are ghost kinetic terms, and the remaining ones lead to a ghost anti-ghost graviton vertex.

For the matter action we introduce a single real scalar field, minimally coupled to gravity
\bea\label{eq:PhiLagrangian}  {\cal S}_{M, p^2} = \frac{1}{2}\int \textrm{d}^d x \sqrt{-g}\left(g^{\mu\nu}\partial_\mu \phi \partial_\nu \phi - m^2 \phi^2 \right),
\eea
where we take the scalar mass $m$ to be zero almost everywhere throughout this work.  We also consider the straightforward generalization to $N_s$ minimally coupled, real scalar fields.

In the basis we choose for our calculation, the ${\cal O}(R^2)$ terms in the action are
\bea\label{eq:R2Lagrangian}  {\cal S}_{R^2} = \int \textrm{d}^d x \sqrt{-g}\left(c_1 R^2 +c_2 C^2 +c_3 G \right),
\eea
where $C^2 = R^{\mu \nu \alpha \beta}R_{\mu \nu \alpha \beta} - 2R^{\mu \nu}R_{\mu \nu} + \frac{1}{3} R^2$ is the square of the Weyl tensor, and $G=R^{\mu \nu \alpha \beta}R_{\mu \nu \alpha \beta} - 4R^{\mu \nu}R_{\mu \nu} + R^2$ is the Gauss-Bonnet term.  This is a convenient basis for the ${\cal O}(R^2)$ operators, since the insertion of the Weyl squared tensor in tree-level diagrams vanishes for the correlation functions we consider.  The Gauss-Bonnet term $G$ is a total derivative in four dimensions, and its integral is a topological invariant.  Although this term contributes only an overall constant factor to the path integral in four dimensions, it can have non-zero contributions in dimensional regularization.  
The Gauss-Bonnet term may contribute to the order we consider, but it does not alter the $c_1$ and $c_2$ dependence arising from the one-loop insertions of the ${\cal O}(R^2)$ terms.

As pointed out in \cite{Laiho:2025kse}, the one-loop calculation of our correlation functions uniquely fixes the divergent counterterm contribution of the $c_1$ coefficient, where the divergence is proportional to $1/\varepsilon$, with $\varepsilon = \frac{1}{2}(4 - d)$ in dimensional regularization.  This appears to contradict the conventional wisdom, which states that the coefficients of the $\sqrt{-g}R^2$ and $\sqrt{-g}C^2$ terms have gauge-dependent, non-universal counterterm contributions in pure gravity \cite{tHooft:1974toh, Goroff:1985th}.  However, the tree-level insertion of the $\sqrt{-g}R^2$ term at tree-level in the curvature correlation function gives a non-vanishing contribution proportional to $c_1$ that is gauge-invariant and is required to cancel the divergences of the one-loop insertions of the Einstein-Hilbert action.  In pure gravity, the $\sqrt{-g}R^2$ and $\sqrt{-g}C^2$ terms in the action may be removed by a field redefinition \cite{tHooft:1974toh, AccettulliHuber:2019jqo}, so that they do not contribute to on-shell S-matrix elements.  However, we are working with correlation functions, where the field redefinition that removes the terms from the action moves them to the external operators.  An explicit calculation of the curvature correlation function shows that the same gauge-invariant result proportional to $c_1$ is obtained even after performing the field transformation.  Thus, a full calculation through NLO of our correlation functions cannot omit the ${\cal O}(R^2)$ operators.  However, since these insertions lead to analytic tree-level contributions, Fourier-transforming them to position space leads to (derivatives of) delta functions that vanish away from the origin.  Thus, lattice calculations of our correlation functions would not be sensitive to the ${\cal O}(R^2)$ terms to this order.  To get a contribution from an ${\cal O}(R^2)$ operator that is not a contact term requires that it be inserted in a loop diagram.  It is then important to calculate these one-loop insertions explicitly, since even in pure gravity the field transformations do not remove the contributions of these operators from our correlation functions.  It turns out, however, that the one-loop insertions of the two ${\cal O}(R^2)$ operators, $\sqrt{-g}R^2$ and $\sqrt{-g}C^2$, do both vanish for pure gravity, as we show.  The $\sqrt{-g}R^2$ contribution does not vanish when (non-conformally coupled) scalar fields are included in the theory.

We also need to consider curvature operators at ${\cal O}(R^3)$, the full set of which is \cite{Goroff:1985th}
\begin{eqn}\label{eq:R3Lagrangian}
{\cal S}_{R^3} &= \kappa^2\int \textrm{d}^d x \sqrt{-g}\Bigg(c'_1 R^{;\mu}R_{;\mu} +c'_2 R_{\alpha \beta;\mu}R^{\alpha \beta; \mu} +c'_3 R^3 + c'_4 R R_{\alpha \beta}R^{\alpha\beta} + c'_5 R_{\alpha\gamma}R_{\beta\delta}R^{\alpha\beta\gamma\delta} + c'_6 R_\alpha^\beta R_\beta^\gamma R_\gamma^\alpha 
\\
				&\hspace{2cm}
+c'_7 R R_{\alpha\beta\gamma\delta}R^{\alpha\beta\gamma\delta} +c'_8 R^{\alpha\beta\gamma\delta}R_{\alpha\beta\gamma\varepsilon}R_\delta^\varepsilon + c'_9 R^{\alpha\beta}_{\gamma\delta}R^{\gamma\delta}_{\varepsilon\zeta}R^{\varepsilon\zeta}_{\alpha\beta} 
+ c'_{10} R_{\alpha\beta\gamma\delta}R^{\alpha \gamma}_{\varepsilon \zeta}R^{\beta\varepsilon\delta\zeta} \Bigg).
\end{eqn}
Of the ${\cal O}(R^3)$ operators, all but the last two may be removed by a field transformation for on-shell matrix elements.  The last two are not linearly independent, as can be shown by a Fierz-like identity \cite{Goroff:1985th}.  Therefore, all of the two-loop divergences can be parameterized by the term proportional to $c'_9$, the Goroff-Sagnotti term.  We present all of the operators, however, because some of the others appear in correlation functions, even though they vanish in on-shell matrix elements.  As it happens, only the first two operators in Eq.~(\ref{eq:R3Lagrangian}) appear in our correlation functions to the order we consider, since these are the only operators that produce vertices with two legs at lowest order.  The fact that some of these operators can be removed by a field transformation, but nonetheless contribute to our correlation functions, is already familiar from the insertions of the ${\cal O}(R^2)$ operators.  To the order we consider in this work, we only need the tree-level insertions of the ${\cal O}(R^3)$ operators, where they contribute terms analytic in the momentum.  Because they are analytic functions of momentum, their Fourier transforms to position space produce only (derivatives of) delta functions, which vanish away from the origin.  Since we are ignoring unobservable (on the lattice) contact terms, we could ignore these contributions.  However, it is useful to compute them for another reason. We use the counterterm structure of the local tree-level contributions at ${\cal O}(R^3)$ to find a relation between the one-loop insertions of the ${\cal O}(R^2)$ operators in the curvature and volume correlators, so that we only need to compute one of them explicitly.  This is similar to what was done in \cite{Laiho:2025kse} for the one-loop Einstein-Hilbert insertions, where we used the result for the curvature correlator at one-loop order to obtain that for the volume correlator.

Appearing at the same order in our correlation functions as the one-loop insertions of the ${\cal O}(R^2)$ pure gravity operators are the ${\cal O}(p^4)$ scalar operators \cite{Eichhorn:2022gku}, given by
\bea\label{eq:Phip4Lagrangian}  {\cal S}_{M, p^4} = \frac{\kappa^2}{2}\int \textrm{d}^d x \sqrt{-g}\left(s_1 (g^{\mu\nu}\partial_\mu \partial_\nu \phi)^2 + s_2 R g^{\mu\nu}\partial_\mu \phi \partial_\nu \phi + s_3 R^{\mu\nu}\partial_\mu \phi \partial_\nu \phi \right),
\eea
where we only include terms consistent with the shift symmetry of the scalar field $\phi \rightarrow \phi + C$, with $C$ constant.

We now turn to the Feynman rules obtained from this effective action, many of which were already presented in \cite{Laiho:2025kse}.

\subsection{The propagators}

\subsubsection{The scalar propagator}

The scalar field propagator at leading order is just that of the free theory, represented diagrammatically as
		\begin{eqn}
		\label{eq:feynrule-scalarprop}
			\begin{tikzpicture}[baseline=(v1.base)]
    		\begin{feynman}
    			\vertex (v1);
				\vertex at ($(v1) + (2cm, 0)$) (v2);
    			\diagram*{
    				(v1) --[momentum = $p$] (v2) 
    			};
    		\end{feynman}
    	\end{tikzpicture}
				=  D(p)
				&= \frac{\ii}{p^2 - m^2}.
		\end{eqn}

\subsubsection{The ghost propagator}

The kinetic terms in the ghost Lagrangian are
		\begin{eqn}
			{\cal L}_\text{gh,kin}
				&= \bar{c}^\mu \partial^2 c_\mu
					+ \Bigg( 1 - \frac{2(1 + \beta)}{d} \Bigg) 
						\bar{c}^\mu \partial_\mu \partial^\nu c_\nu,
		\end{eqn}
	which yield the vector propagator
		\begin{eqn}
			S_{\mu \nu}(p)
				&= \frac{\ii}{p^2}
					\Bigg\{
						\Bigg( 1 - \frac{d}{2 (d-1-\beta)} \Bigg) p_\mu p_\nu - g_{\mu \nu}
					\Bigg\}.
		\end{eqn}

We represent the ghost propagator diagrammatically as
		\begin{eqn}
    	\begin{tikzpicture}[baseline=(v1.base)]
    		\begin{feynman}
    			\vertex (v1) {$\mu$};
				\vertex at ($(v1) + (2cm, 0)$) (v2) {$\nu$};
    			\diagram*{
    				(v1) --[fermion, dashed, momentum = $p$] (v2) 
    			};
    		\end{feynman}
    	\end{tikzpicture}
			&=  S_{\mu \nu}(p).
		\end{eqn}

\subsubsection{The graviton propagator}

The graviton's kinetic terms come from the second-order expansion of the Einstein-Hilbert action,
		\begin{eqn}
			{\cal L}_\text{EH,kin}
				&= - \partial h^\mu \partial h_\mu
					- \frac{1}{2} h^{\mu \nu} \partial^2 h_{\mu \nu}
					+ \partial h^\nu \partial_\nu h
					+ \frac{1}{2} h \partial^2 h,
		\end{eqn}
	along with the gauge-fixing action
		\begin{eqn}
			{\cal L}_\text{gf}
				&= \frac{1}{2 \alpha}
					\Bigg( \partial h^\mu - \frac{1 + \beta}{d} \partial^\mu h \Bigg)
					\Bigg( \partial h_\mu - \frac{1 + \beta}{d} \partial_\mu h \Bigg).
		\end{eqn}
	The resulting propagator is conveniently given as follows. 
    We define the symmetric tensor structures 
		\begin{eqn}
			G_{\mu \nu \rho \sigma}
				&= \sfrac{1}{2} \big( g_{\mu \rho} g_{\nu \sigma} 
					+ g_{\mu \sigma} g_{\nu \rho} \big),
		\hspace{.5cm}
			\tr_{\mu \nu \rho \sigma}
				=  g_{\mu \nu} g_{\rho \sigma},
		\hspace{.5cm}
			A_{\mu \nu \rho \sigma}
				= \frac{p_\mu p_\nu p_\rho p_\sigma}{p^4},
		\\
			B {}_{\mu \nu \rho \sigma}
				&= \frac{1}{2 p^2} \big( g_{\mu \nu} p_\rho p_\sigma + g_{\rho \sigma}p_\mu p_\nu \big),
		\hspace{.5cm}
			\tilde{C} {}_{\mu \nu \rho \sigma}
				= \frac{1}{4 p^2} \big( g_{\mu \rho} p_\nu p_\sigma + g_{\mu \sigma}p_\nu p_\rho + g_{\nu \rho} p_\mu p_\sigma + g_{\nu \sigma} p_\mu p_\rho\big).
		\end{eqn}
The $d$-dimensional graviton propagator in terms of these tensor structures is then
\begin{eqn} \label{eq:graviton_propagator_d_dim} \Delta_{\mu \nu \rho \sigma}(p) = \frac{\ii}{p^2}\Bigg[G_{\mu \nu \rho \sigma} + \frac{1}{2-d}{\rm tr}_{\mu \nu \rho \sigma} - \frac{(2\beta - d +2)\big[\alpha(d-2)(2\beta -3d +2)+2\beta +d^2 -3d +2\big]}{(d-2)(\beta-d+1)^2} A_{\mu \nu \rho \sigma}  \\ 
  +  \frac{2(2\beta -d +2)}{(d-2)(\beta-d+1)}B_{\mu \nu \rho \sigma} + (4\alpha-2)\tilde{C}_{\mu \nu \rho \sigma} \Bigg]. \ \ \ \ \ \ \ \ \ \ \ \ \ \ \ \ \ \ \ \ \ \ \ \ \ \ \ \ \ \ \ \ \ \ \ \ \ \ \ \ \ \ \ \ \ \ \ \ \ \ \ \ \ \ \ \ \ \ \ \ \ \ \ \ 
\end{eqn}
Specifying to 4 dimensions, the graviton propagator becomes
\bea\label{eq:graviton_propagator}  \Delta_{\mu \nu \rho \sigma}(p) = \frac{\ii}{p^2}\left[G_{\mu \nu \rho \sigma} 
-\frac{1}{2} {\rm tr}_{\mu \nu \rho \sigma} - \frac{2(\beta-1)\big[2\alpha(\beta-5)+\beta+3 \big]}{(\beta-3)^2}A_{\mu \nu \rho \sigma} + \frac{2(\beta-1)}{\beta-3}B_{\mu \nu \rho \sigma} +(4\alpha-2)\tilde{C}_{\mu \nu \rho \sigma} \right]. \nonumber \\
\eea

We represent the graviton propagator diagrammatically as
		\begin{eqn}
    	\begin{tikzpicture}[baseline=(v1.base)]
    		\begin{feynman}
    			\vertex (v1) {$\mu \nu$};
				\vertex at ($(v1) + (2cm, 0)$) (v2) {$\rho \sigma$};
    			\diagram*{
    				(v1) --[boson, momentum = $p$] (v2) 
    			};
    		\end{feynman}
    	\end{tikzpicture}
			&=  \Delta_{\mu \nu \rho \sigma}(p).
		\end{eqn}

\subsection{Volume external insertions}
\label{sec:volume-external-insertions}

When calculating a correlator that includes an invariantized quantity it follows that at $X$ we will have not only the ``standard'' external vertex factor but also an infinite series of external vertices arising from the invariantization. As in Sect.~\ref{sec:CoordCorrect}, we call these {\em coordinate corrections}. For both the volume factor and the scalar curvature, it is possible to have standard insertions and coordinate corrections at the same order.

\subsubsection{One-point: standard}

The standard term at ${\cal O}(\kappa)$, $\kappa h / 2$, yields a one-point external vertex, which we determine by considering the two-point function
		\begin{eqn}
			\ev{ \sfrac{1}{2} \kappa h(x) h_{\rho \sigma}(y)}
				&= \sfrac{1}{2} \kappa \eta^{\mu \nu} \ev{h_{\mu \nu}(x) h_{\rho \sigma}(y)}.
		\end{eqn}
	Thus the external vertex factor for this term is
		\begin{eqn}\label{eq:onelegV}
			\begin{tikzpicture}[baseline=(b.base)]
    		\begin{feynman}
    			\vertex [dot] (v1) {};
				\vertex at ($(v1) + (0, -0.09cm)$) (b);
				\vertex at ($(v1) + (1cm, 0)$) (v2);
    			\diagram*{
    				(v1) --[boson, momentum=$p$] (v2) 
    			};
    		\end{feynman}
    	\end{tikzpicture}
			&= 	
			\sfrac{1}{2}\kappa \eta^{\mu \nu}.
		\end{eqn}

\subsubsection{One-point: coordinate corrections}

The coordinate correction term at ${\cal O}(\kappa)$, $ - \kappa \partial_\mu \mathsf{X}_1^\mu$, also yields a one-point external vertex.

\begin{eqn} \label{eq:onelegV_CC}
			\begin{tikzpicture}[baseline=(b.base)]
    		\begin{feynman}
    			\vertex [crossed dot] (v1) {};
				\vertex at ($(v1) + (0, -0.09cm)$) (b);
				\vertex at ($(v1) + (1cm, 0)$) (v2);
    			\diagram*{
    				(v1) --[boson, momentum=$p$] (v2) 
    			};
    		\end{feynman}
    	\end{tikzpicture}
			=
				 - \kappa \frac{1}{p^2} \bigg( p^\mu p^\nu - \sfrac{1}{2} p^2 \eta^{\mu \nu} \bigg).
		\end{eqn}

\subsection{Scalar curvature external insertions}
\label{sec:scalar-curvature-external-insertions}

\subsubsection{One-point: standard}

The linear term in the expansion of $R$ is
		\begin{eqn}\label{eq:R1}
			R_1
				&= \partial_\mu \partial_\nu h^{\mu \nu}
					- \partial^2 h,
		\end{eqn}
	yielding the external vertex factor
		\begin{eqn}
          \begin{tikzpicture}[baseline=(b.base)]
    		\begin{feynman}
    			\vertex [dot] (v1) {};
				\vertex at ($(v1) + (0, -0.09cm)$) (b);
				\vertex at ($(v1) + (1cm, 0)$) (v2);
    			\diagram*{
    				(v1) --[boson, momentum=$p$] (v2) 
    			};
    		\end{feynman}
    	\end{tikzpicture}
			&= E_h^{\mu \nu}(p)
			= \kappa \big( p^2 \eta^{\mu \nu} - p^\mu p^\nu \big).
		\end{eqn}

\subsubsection{Two-point: standard}

The quadratic term in the expansion of $R$ is
		\begin{eqn}
			R_2
				&= h^{\mu \nu} \partial_\mu \partial_\nu h
					- \sfrac{1}{4} \partial_\mu h \partial^\mu h
					- \partial_\mu h^{\mu \nu} \partial_\alpha h {}_\nu {}^\alpha
					+ \partial_\mu h \partial_\nu h^{\mu \nu}
		\\
				&\hspace{5cm}
					- 2 h^{\mu \nu} \partial_\nu \partial_\alpha h {}_\mu {}^\alpha
					+ h^{\mu \nu} \partial^2 h_{\mu \nu}
					- \sfrac{1}{2} \partial_\alpha h_{\mu \nu} \partial^\mu h^{\nu \alpha}
					+ \sfrac{3}{4} \partial_\alpha h_{\mu \nu} \partial^\alpha h^{\mu \nu}.
		\end{eqn}
	We denote the resulting external vertex by
		\begin{eqn}
    	\begin{tikzpicture}[baseline=(v.base)]
    		\begin{feynman}
    			\vertex[dot] (v) {};
				\vertex at ($(v) + (1cm, 1cm)$) (v1) {$\mu \nu$};
				\vertex at ($(v) + (1.4cm, 0)$) (v2) {$\rho \sigma$};
    			\diagram*{
    				(v) --[boson, momentum = $p_1$] (v1);
    				(v) --[boson, momentum' = $p_2$] (v2);
				};
    		\end{feynman}
    	\end{tikzpicture}
			&= E_{h^2}^{\mu \nu \rho \sigma}(p_1, p_2),
		\end{eqn}
	and it is given explicitly by
		\begin{eqn}
			E_{h^2}^{\mu \nu \rho \sigma}(p_1, p_2)
				&= \kappa^2 \bigg(
						- p_2^\mu p_2^\nu \eta^{\rho \sigma} 
							- p_1^\rho p_1^\sigma \eta^{\mu \nu}
						+ \sfrac{1}{2} (p_1 \cdot p_2) \eta^{\mu \nu} \eta^{\rho \sigma}
						+ 2 p_1^\mu p_2^\rho \eta^{\nu \sigma}
						- p_1^\rho p_2^\sigma \eta^{\mu \nu}
						- p_1^\mu p_2^\nu \eta^{\rho \sigma}
		\\
				&\hspace{1cm}
						+ 2 p_2^\mu p_2^\rho \eta^{\nu \sigma}
						+ 2 p_1^\mu p_1^\rho \eta^{\nu \sigma}
						- \eta^{\mu \rho} \eta^{\nu \sigma} \big(p_1^2 + p_2^2\big)
						+ p_1^\rho p_2^\mu \eta^{\nu \sigma}
						- \sfrac{3}{2} (p_1 \cdot p_2) \eta^{\mu \rho} \eta^{\nu \sigma} 
					\bigg).
		\end{eqn}

\subsubsection{Two-point: coordinate corrections}

The invariantized scalar curvature also receives a coordinate correction at ${\cal O}(\kappa^2)$, given by Eq.~(\ref{eq:RwCoordinateCorrections}):
		\begin{eqn}
            \label{eq:scalar-curvature-coordinate-correction_position}
			- \kappa^2 \mathsf{X}_1^\alpha \partial_\alpha R_1
				&= - \kappa^2 
					\partial_\beta \big( \partial_\mu \partial_\nu h^{\mu \nu}(x)
					- \partial^2 h(x) \big)
					\int \dd[d]{x'} G(x,x') \bigg( 
					\partial_\alpha h^{\alpha \beta}(x') - \sfrac{1}{2} \partial^\beta h(x') \bigg).
		\end{eqn}
	This yields an external vertex
		\begin{eqn}
		\label{eq:scalar-curvature-coordinate-correction}
		    	\begin{tikzpicture}[baseline=(v.base)]
    		\begin{feynman}
    			\vertex[crossed dot] (v) {};
				\vertex at ($(v) + (1cm, 1cm)$) (v1) {$\mu \nu$};
				\vertex at ($(v) + (1.4cm, 0)$) (v2) {$\rho \sigma$};
    			\diagram*{
    				(v) --[boson, momentum = $p_1$] (v1);
    				(v) --[boson, momentum' = $p_2$] (v2);
				};
    		\end{feynman}
    	\end{tikzpicture}
				= \tilde{E}_{h^2}^{\mu \nu \rho \sigma}(p_1, p_2)
				&= \frac{\kappa^2}{2} \Bigg\{
						\frac{1}{p_1^2} \big( - \eta^{\mu \nu} (p_1 \cdot p_2) 
							+ p_1^\mu p_2^\nu + p_1^\nu p_2^\mu \big)
							\big( p_2^\rho p_2^\sigma - p_2^2 \eta^{\rho \sigma} \big)
		\\
				&\hspace{3cm}
						+ \frac{1}{p_2^2} \big( - \eta^{\rho \sigma} (p_1 \cdot p_2) 
							+ p_1^\rho p_2^\sigma + p_1^\sigma p_2^\rho \big)
							\big( p_1^\mu p_1^\nu - p_1^2 \eta^{\mu \nu} \big)
					\Bigg\}.
		\end{eqn}

\subsubsection{Three-point: coordinate corrections}

The three-point coordinate corrections are also needed for our calculation.  Only the last term in the second set of parentheses in Eq.~(\ref{eq:RwCoordinateCorrections}) leads to a non-zero contribution for the curvature correlation function to the order we consider.  In position space, this contribution is

            \begin{eqn}
            \label{eq:h3_scalar-curvature-coordinate-correction_position}
                - \kappa^3 \partial_\alpha R_1 \mathsf{X}_2^\alpha  &= - \kappa^3 \partial_\alpha\big( \partial_\mu \partial_\nu h^{\mu \nu}(x)
					- \partial^2 h(x) \big)
                    \\
				&  \hspace{2cm}
                  \times  \int \textrm{d}^dx' G(x,x')\left[J_2^\alpha(x')
                    + K_1(x') \int \textrm{d}^dx'' 
                    G(x',x'')\big(\partial_\lambda h^{\lambda\alpha}(x'') - \frac{1}{2}\partial^\alpha h(x'') \big) \right],
            \end{eqn}

\noindent where $J_2^\alpha$ and $K_1$ are given in Eq.~(\ref{eq:J2-K1-def}).  The Fourier transform of this vertex is denoted schematically as

            \begin{eqn}
		\label{eq:h3-coordinate-correction} 	
			\begin{tikzpicture}[baseline=(v.base)]
    		\begin{feynman}
    			\vertex[crossed dot] (v) {};
				\vertex at ($(v) + (-1.5cm, 0)$) (v1) {$\eta \lambda$};
				\vertex at ($(v) + (1.06, 1.06cm)$) (v2) {$\sigma \xi$};
                    \vertex at ($(v) + (1.06cm, -1.06cm)$) (v3) {$\mu \nu$};
    			\diagram*{
    				(v) --[boson, momentum' = $p_1$] (v1);
    				(v) --[boson, momentum' = $p_2$] (v2);
                        (v) --[boson, momentum' = $p_3$] (v3);
				};
    		\end{feynman}
    	\end{tikzpicture}
          = \tilde{E}_{h^3}^{\eta \lambda \sigma \xi \mu \nu}(p_1, p_2, p_3).
            \end{eqn}
We do not quote the full result for this vertex due to the length of the resulting expression.

\subsection{The graviton self-interactions}

Expanding the Einstein-Hilbert Lagrangian $(-2/\kappa^2) \sqrt{-g} R$ in $h_{\mu \nu}$ yields an infinite series of graviton self-interactions. For the purposes of this work we need only the three-graviton vertex.  We do not show the expansion of the Lagrangian to this order here, since there are close to thirty terms, but it can be found in \cite{Laiho:2025kse}.

The corresponding momentum space vertex requires a permutation over all three momenta, leading to six momentum combinations for every term in the expanded action.  Given the length of the resulting expression, we do not present it here.  We denote the vertex as
		\begin{eqn}
    	\begin{tikzpicture}[baseline=(v.base)]
    		\begin{feynman}
    			\vertex (v);
				\vertex at ($(v) + (1cm, 1cm)$) (h1) {$\mu \nu$};
				\vertex at ($(v) + (1cm, -1cm)$) (h2) {$\rho \sigma$};
				\vertex at ($(v) + (-1.4cm, 0)$) (h3) {$\alpha \beta$}; 
    			\diagram*{
    				(v) --[boson, momentum = $p_1$] (h1);
    				(v) --[boson, momentum = $p_2$] (h2);
    				(v) --[boson, momentum = $p_3$] (h3);
    			};
    		\end{feynman}
    	\end{tikzpicture}
			&= V^{\mu \nu \rho \sigma \alpha \beta}_{h^3}(p_1, p_2, p_3).
		\end{eqn}

\subsection{The ghost-graviton vertex}

The ghost-graviton interaction terms are given in Eq.~(\ref{eq:ghost_lagrangian}), leading to
		\begin{eqn}
			{\cal L}_{c \bar{c} h}
				&= \kappa
					\Bigg\{
						\Bigg( 1 - \frac{2 (1 + \beta)}{d} \Bigg) 
							\bar{c}^\mu h_{\nu \rho} \partial^\rho \partial_\mu c^\nu
						- \frac{1 + \beta}{d} 
							\big( \bar{c}^\mu \partial_\mu c^\nu \partial_\nu h
								+ \bar{c}^\mu c^\nu \partial_\mu \partial_\nu h \big)
						- \frac{2(1 + \beta)}{d} 
							\bar{c}^\mu \partial_\mu h_{\nu \rho} \partial^\rho c^\nu
		\\
				&\hspace{2cm}
						+ \bar{c}^\mu \partial_\mu c^\nu \partial_\rho {h_\nu}^\rho
						+ \bar{c}^\mu c^\nu \partial_\nu \partial_\rho {h_\nu}^\rho
						+ \bar{c}^\mu h_{\mu \nu} \partial^2 c^\nu
						+ \bar{c}^\mu \partial_\nu h_{\mu \rho} \partial^\rho c^\nu
						+ \bar{c}^\mu \partial_\rho h_{\mu \nu} \partial^\rho c^\nu
					\Bigg\}.
		\end{eqn}
	This yields a three-point vertex, which we denote
		\begin{eqn}
    	\begin{tikzpicture}[baseline=(v.base)]
    		\begin{feynman}
    			\vertex (v);
				\vertex at ($(v) + (1cm, 1cm)$) (cbar) {$\mu$};
				\vertex at ($(v) + (1cm, -1cm)$) (c) {$\nu$};
				\vertex at ($(v) + (-1.4cm, 0)$) (grav) {$\rho \sigma$};    			
    			\diagram*{
    				(cbar) --[charged scalar] (v) 
						--[charged scalar, momentum' = $k$] (c),
					(v) --[boson, momentum' = $p$] (grav)
    			};
    		\end{feynman}
    	\end{tikzpicture}
			&= V^{\mu \nu \rho \sigma}_{\bar{c} c h}(k,p),
		\end{eqn}
	where we omit mention of the antighost momentum because it does not appear in the vertex (since no derivatives act on $\bar{c}$ in the Lagrangian). Explicitly, this vertex is
		\begin{eqn}
			V^{\mu \nu \rho \sigma}_{\bar{c} c h}(k,p)
				&= - \ii \kappa
					\Bigg\{
						\Bigg( 1 - \frac{2(1 + \beta)}{d} \Bigg) 
							k^\mu k^\rho \eta^{\nu \sigma}
						- \frac{1 + \beta}{d} 
							\big( k^\mu p^\nu \eta^{\rho \sigma}
								+ p^\mu p^\nu \eta^{\rho \sigma} \big)
						- \frac{2(1 + \beta)}{d} p^\mu k^\rho \eta^{\nu \sigma}
		\\
				&\hspace{2cm}
						+ k^\mu p^\rho \eta^{\nu \sigma}
						+ p^\nu p^\rho \eta^{\mu \sigma}
						+ k^2 \eta^{\mu \rho} \eta^{\nu \sigma}
						+ k^\rho p^\nu \eta^{\mu \sigma}
						+ (k \cdot p) \eta^{\mu \rho} \eta^{\nu \sigma}
					\Bigg\}.
		\end{eqn}

\subsection{Two-scalar single-graviton vertex}

The two-scalar single-graviton interaction terms are
		\begin{eqn}
			{\cal L}_{\phi^2 h}
				&= 
				 \kappa \bigg(
					\sfrac{1}{4} h \big[ (\partial \phi)^2 - m^2 \phi^2 \big]
						- \sfrac{1}{2} h^{\mu \nu} \partial_\mu \phi \partial_\nu \phi
					\bigg),
		\end{eqn}
	and yield the vertex
		\begin{eqn}
		\label{eq:two-scalar-one-graviton-vertex}
    	\begin{tikzpicture}[baseline=(v.base)]
    		\begin{feynman}
    			\vertex (v);
				\vertex at ($(v) + (1cm, 1cm)$) (phi1);
				\vertex at ($(v) + (1cm, -1cm)$) (phi2);
				\vertex at ($(v) + (-1.4cm, 0)$) (grav) {$\mu \nu$};    			
    			\diagram*{
    				(v) --[momentum = $k_1$] (phi1);
					(v) --[momentum = $k_2$] (phi2);
					(v) --[boson] (grav);
    			};
    		\end{feynman}
    	\end{tikzpicture}
			&= V^{\mu \nu}_{\phi^2 h}(k_1, k_2)
			= \sfrac{1}{2} i \kappa
				\bigg( k_1^\mu k_2^\nu + k_1^\nu k_2^\mu - \eta^{\mu \nu} (k_1 \cdot k_2 + m^2)
					\bigg).
		\end{eqn}

\subsection{\label{higher_deriv} Higher derivative operator insertions}

For the one-loop insertions of $\sqrt{-g}R^2$ and $\sqrt{-g}C^2$, we need their expansions through cubic order.

\subsubsection{Quadratic $\sqrt{-g}R^2$ vertex}

 The operator $\sqrt{-g}R^2$ expanded to quadratic order is
\begin{eqn}\label{eq:quadR2vertex}
			{\cal L}_{R^2, h^2}
				&= c_1 \kappa^2
					\Bigg\{ 
                       \partial_\beta \partial_\alpha h^{\alpha \beta} \partial_\delta \partial_\gamma h^{\gamma \delta}
                       - 2 \partial_\beta \partial_\alpha h^{\alpha \beta} \partial^2 h
                       + (\partial^2 h)^2
\Bigg\}.
		\end{eqn}

\subsubsection{Quadratic $\sqrt{-g}C^2$ vertex}

The operator $\sqrt{-g}C^2$ expanded to quadratic order is
\begin{eqn}
      {\cal L}_{C^2, h^2}
				&= c_2 \kappa^2
					\Bigg\{ -\sfrac{1}{2}\partial_\rho \partial_\sigma h \partial^\rho \partial^\sigma h
        - \partial_\alpha \partial^\rho h^{\alpha \beta} \partial_\sigma \partial_\beta h_\rho^\sigma
        + \partial^\rho \partial^\beta h \partial_\sigma \partial_\beta h_\rho^\sigma
        -\partial_\alpha \partial^\rho h^{\alpha \beta} \partial_\sigma \partial_\rho h_\beta^\sigma
    \\
				&\hspace{1cm}
            + \partial^\rho \partial^\beta h \partial_\sigma \partial_\rho h_\beta^\sigma
        +\sfrac{1}{3}\partial_\beta \partial_\alpha h^{\alpha \beta} \partial_\sigma \partial_\rho h^{\sigma \rho}
             -\sfrac{2}{3}\partial^2 h \partial_\sigma \partial_\rho h^{\rho \sigma}
             -\sfrac{1}{2} \partial^2 h^{\alpha \beta} \partial^2 h_{\alpha \beta}
             \\
				&\hspace{1cm}
            +2 \partial_\alpha \partial^\rho h^{\alpha \beta} \partial^2 h_{\beta \rho}
            -\partial^\rho \partial^\beta h \partial^2 h_{\beta \rho}
            +\sfrac{1}{3} \partial^2 h \partial^2 h
            +\partial_\beta \partial_\alpha h_{\rho \sigma} \partial^\sigma \partial^\rho h^{\alpha \beta}
            \\
				&\hspace{1cm}
            - \partial_\beta \partial_\rho h_{\alpha \sigma} \partial^\sigma \partial^\rho h^{\alpha \beta}
            - \partial_\sigma \partial_\beta h_{\alpha \rho} \partial^\sigma \partial^\rho h^{\alpha \beta}
            + \partial_\sigma \partial_\rho h_{\alpha \beta} \partial^\sigma \partial^\rho h^{\alpha \beta}       
     \Bigg\}.
		\end{eqn}

We denote these vertices by a solid square box,

        \bea \begin{tikzpicture}[baseline=(b.base)]
    		\begin{feynman}
    			\vertex [] (v1) {$\mu \nu$};
				\vertex [square dot] at ($(v1) + (1cm, 0)$) (b) {};
				\vertex [] at ($(v1) + (2cm, 0)$) (v2) {$\rho \sigma$};
    			\diagram*{
    				(v1) --[boson, momentum = $p_1$] (b)
                             --[boson, momentum = $p_2$] (v2)
    			};
    		\end{feynman}
    	\end{tikzpicture}	
        = V_{h^2, (R^2, C^2)}^{\mu \nu \rho \sigma}  \left(p_1,p_2\right).
\eea

\subsubsection{Cubic $\sqrt{-g}R^2$ and $\sqrt{-g}C^2$ vertices}

The operator $\sqrt{-g}R^2$ expanded to cubic order is
\begin{eqn}
      {\cal L}_{R^2, h^3}
				&= c_1 \kappa^3
                        \Bigg\{ 
               2 h^{\alpha \beta} \partial_\beta \partial_\alpha h \partial_\delta \partial_\gamma h^{\gamma \delta}
    -2 h^{\alpha \beta} \partial_\beta \partial_\gamma h_\alpha^\gamma \partial_\varepsilon \partial_\delta h^{\delta \varepsilon}
       -\sfrac{1}{2} \partial_\beta h \partial^\beta h \partial_\varepsilon \partial_\delta h^{\delta \varepsilon}
       -2 \partial_\alpha h^{\alpha \beta} \partial_\gamma h_\beta^\gamma \partial_\varepsilon \partial_\delta h^{\delta \varepsilon}
                \\
				&\hspace{1cm}
        +2 \partial_\beta h \partial_\gamma h_\beta^\gamma \partial_\varepsilon \partial_\delta h^{\delta \varepsilon}
        -2 h^{\alpha \beta} \partial_\gamma \partial_\beta h_\alpha^\gamma \partial_\varepsilon \partial_\delta h^{\delta \varepsilon}
        + \sfrac{1}{2} h \partial_\gamma \partial_\beta h^{\beta \gamma} \partial_\varepsilon \partial_\delta h^{\delta \varepsilon}
        +2 h^{\alpha \beta} \partial^2 h_{\alpha \beta} \partial_\varepsilon \partial_\delta h^{\delta \varepsilon}
                        \\
				&\hspace{1cm}
        - \partial_\beta h_{\alpha \gamma} \partial^\gamma h^{\alpha \beta} \partial_\varepsilon \partial_\delta h^{\delta \varepsilon}
        + \sfrac{3}{2} \partial_\gamma h_{\alpha \beta} \partial^\gamma h^{\alpha \beta} \partial_\varepsilon \partial_\delta h^{\delta \varepsilon}
        -2 h^{\alpha \beta} \partial_\beta \partial_\alpha h \partial^2 h
        +2 h^{\alpha \beta} \partial_\beta \partial_\gamma h_\alpha^\gamma \partial^2 h
                     \\
    			&\hspace{1cm}
        + \sfrac{1}{2} \partial_\beta h \partial^\beta h \partial^2 h
        +2 \partial_\alpha h^{\alpha \beta} \partial_\gamma h_\beta^\gamma \partial^2 h
        -2 \partial_\beta h \partial_\gamma h_\beta^\gamma \partial^2 h
        +2 h^{\alpha \beta} \partial_\gamma \partial_\beta h_\alpha^\gamma \partial^2 h
                    \\
				&\hspace{1cm}
        - h \partial_\gamma \partial_\beta h^{\beta \gamma} \partial^2 h
        -2 h^{\alpha \beta} \partial^2 h_{\alpha \beta} \partial^2 h
        +\sfrac{1}{2} h (\partial^2 h)^2 
        +\partial_\beta h_{\alpha \gamma} \partial^\gamma h^{\alpha \beta} \partial^2 h
        -\sfrac{3}{2} \partial_\gamma h_{\alpha \beta} \partial^\gamma h^{\alpha \beta} \partial^2 h
    \Bigg\}.
		\end{eqn}
We do not quote the result of the $\sqrt{-g}C^2$ operator expanded to cubic order given the large number of terms that appear, nor do we quote the momentum-space Feynman rules for either vertex for the same reason.  The expansion of the $\sqrt{-g}C^2$ operator to this order was done using {\sc xAct} \cite{Martin-Garcia:2007bqa, Martin-Garcia:2008yei, Martin-Garcia:2008ysv, Brizuela:2008ra, Gomez-Lobo:2011kaw, Pitrou:2013hga, Nutma:2013zea, Levi:2017kzq} for {\sc Mathematica} \cite{Mathematica}, and a custom code was written to generate its momentum-space vertex, including all of the momentum permutations.

We denote these vertices as
		\begin{eqn}
    	\begin{tikzpicture}[baseline=(v.base)]
    		\begin{feynman}
    			\vertex[square dot] (v) {};
				\vertex at ($(v) + (1cm, 1cm)$) (h1) {$\mu \nu$};
				\vertex at ($(v) + (1cm, -1cm)$) (h2) {$\rho \sigma$};
				\vertex at ($(v) + (-1.4cm, 0)$) (h3) {$\alpha \beta$}; 
    			\diagram*{
    				(v) --[boson, momentum = $p_1$] (h1);
    				(v) --[boson, momentum = $p_2$] (h2);
    				(v) --[boson, momentum = $p_3$] (h3);
    			};
    		\end{feynman}
    	\end{tikzpicture}
			&= V^{\mu \nu \rho \sigma \alpha \beta}_{h^3, (R^2, C^2)}(p_1, p_2, p_3).
		\end{eqn}

\subsection{Higher derivative scalar operators}

Expanding the ${\cal O}(p^4)$ scalar field operators of Eq.~(\ref{eq:Phip4Lagrangian}) out to linear order in $h_{\mu\nu}$, we find
\bea \label{eq:lagrangianOp4Oh}  L_{M,p^4} &= \kappa^2 \Big\{s_1\Big[\frac{1}{2}(\partial^2\phi)^2 + \frac{1}{4}\kappa h (\partial^2\phi)^2
+ \kappa h^{\mu\nu}\partial_\mu\partial_\nu\phi\partial^2 \phi\Big] + \frac{\kappa s_2}{2}\Big(\partial^\mu \partial^\nu h_{\mu \nu} - \partial^2 h\Big)\partial^\alpha \phi \partial_\alpha \phi \nonumber \\ &\hspace{1cm}
+ \frac{\kappa s_3}{4}\Big(-\partial^2 h^{\mu\nu} - \partial^\mu \partial^\nu h + \partial^\mu \partial^\sigma h_\sigma^\nu
+\partial^\nu \partial^\sigma h_\sigma^\mu\Big)\partial_\mu \phi \partial_\nu \phi \Big\}.
\eea

The first term in brackets in Eq.~(\ref{eq:lagrangianOp4Oh}) leads to the two-leg scalar vertex
\bea \begin{tikzpicture}[baseline=(b.base)]
    		\begin{feynman}
    			\vertex [] (v1) {};
				\vertex [square dot] at ($(v1) + (1cm, 0)$) (b) {};
				\vertex [] at ($(v1) + (2cm, 0)$) (v2) {};
    			\diagram*{
    				(v1) --[momentum = $p_1$] (b)
                             --[momentum = $p_2$] (v2)
    			};
    		\end{feynman}
    	\end{tikzpicture}	
        = V_{\phi^2, s_1}\left(p_1,p_2\right)= i \kappa^2 s_1 p_1^2 p_2^2.
\eea
The remaining terms lead to a one-graviton, two-scalar interaction vertex
\begin{eqn}
		\label{eq:two-scalar-one-graviton-vertex-s}
    	\begin{tikzpicture}[baseline=(v.base)]
    		\begin{feynman}
    			\vertex [square dot] (v) {};
				\vertex at ($(v) + (1cm, 1cm)$) (phi1);
				\vertex at ($(v) + (1cm, -1cm)$) (phi2);
				\vertex at ($(v) + (-1.4cm, 0)$) (grav) {$\mu \nu$};    			
    			\diagram*{
    				(v) --[momentum = $p_1$] (phi1);
					(v) --[momentum = $p_2$] (phi2);
					(grav) --[boson, momentum = $p_3$] (v);
    			};
    		\end{feynman}
    	\end{tikzpicture}
			&= V^{\mu \nu}_{\phi^2 h, p^4}(p_1, p_2, p_3),
		\end{eqn}
where the vertex is given explicitly by
\begin{eqn}
		\label{eq:two-scalar-one-graviton-vertex-s-p4}
V^{\mu \nu}_{\phi^2 h, p^4}(p_1, p_2, p_3)
			&=  i \kappa^3 \Bigg\{
				s_1\Bigg( \frac{1}{2} \eta^{\mu \nu}p_1^2 p_2^2 + p_2^2 p_1^\mu p_1^\nu +p_1^2 p_2^\mu p_2^\nu 
					\Bigg) 
                + s_2\Bigg(p_3^\mu p_3^\nu - p_3^2\eta^{\mu\nu}\Bigg)p_1 \cdot p_2  \\
				&\hspace{0.4cm}
                + \frac{s_3}{4}\Bigg(-p_3^2 p_1^\mu p_2^\nu - p_3^2 p_1^\nu p_2^\mu 
                -2 (p_1\cdot p_3) (p_2\cdot p_3)\eta^{\mu\nu} +2 (p_1\cdot p_3) p_3^\mu p_2^\nu +2 (p_2\cdot p_3) p_3^\mu p_1^\nu \Bigg) \Bigg\}.
		\end{eqn}

\subsection{${\cal O}(R^3)$ operators}

Finally, we need the ${\cal O}(R^3)$ operators expanded to quadratic order in $h_{\mu\nu}$,
\begin{eqn}
			{\cal L}_{R^3,h^2}=\kappa^2 \Bigg\{c'_1\Bigg(\partial^\mu\partial^2 h 
            -\partial^\mu\partial^\alpha\partial^\beta h_{\alpha \beta}\Bigg)^2 
            +\frac{c'_2}{4}\Bigg(\partial_\mu \partial^2 h_{\alpha \beta}
            +\partial_\mu \partial_\alpha \partial_\beta h -\partial_\mu \partial_\alpha \partial_\gamma h^{\gamma}_{\beta}
            -\partial_\mu \partial_\beta \partial_\gamma h^\gamma_\alpha \Bigg)^2 \Bigg\},
\end{eqn}
where we see only the first two operators in Eq.~(\ref{eq:R3Lagrangian}) contribute to this order.  We denote the two-leg vertex by
\bea \begin{tikzpicture}[baseline=(b.base)]
    		\begin{feynman}
    			\vertex [] (v1) {$\mu \nu$};
				\vertex [square dot] at ($(v1) + (1cm, 0)$) (b) {};
				\vertex [] at ($(v1) + (2cm, 0)$) (v2) {$\rho \sigma$};
    			\diagram*{
    				(v1) --[boson, momentum = $p_1$] (b)
                             --[boson, momentum = $p_2$] (v2)
    			};
    		\end{feynman}
    	\end{tikzpicture}	
        = V_{h^2, p^6}^{\sigma \xi \eta \lambda}  \left(p_1,p_2\right),
\eea
where the expression for the vertex is 
\begin{eqn}
		\label{eq:R3-graviton-vertex}
V^{\sigma \xi \eta \lambda}_{h^2, p^6}(p_1, p_2)
			&=  2i  \kappa^2 p_1\cdot p_2\Bigg[
				 c'_1\Bigg( -p_1^2 p_2^\eta p_2^\lambda\eta^{\sigma \xi}-p_2^2 p_1^\sigma p_1^\xi \eta^{\eta\lambda}
                 + p_1^\sigma p_1^\xi p_2^\eta p_2^\lambda + p_1^2 p_2^2 \eta^{\eta \lambda}\eta^{\sigma \xi}
					\Bigg) \\
				&\hspace{0.4cm}
                + \frac{c'_2}{4}  \Bigg(p_1^2 p_2^2 \eta^{\sigma \eta}\eta^{\xi \lambda} + (p_1\cdot p_2)^2\eta^{\sigma \xi}\eta^{\eta \lambda} +2(p_1\cdot p_2) p_1^\sigma p_2^\eta \eta^{\xi \lambda}
                +p_1^2 p_2^\sigma p_2^\xi \eta^{\eta \lambda} \\
				&\hspace{0.4cm}
                +p_2^2 p_1^\eta p_1^\lambda \eta^{\sigma \xi} -p_1^2 p_2^\sigma p_2^\eta \eta^{\xi \lambda}
                -p_2^2 p_1^\eta p_1^\sigma \eta^{\xi \lambda} - p_1^2 p_2^\eta p_2^\xi \eta^{\sigma \lambda} 
                -p_2^2p_1^\sigma p_1^\lambda\eta^{\eta \xi} \\
				&\hspace{0.4cm}
                -2(p_1\cdot p_2)p_1^\lambda p_2^\eta \eta^{\sigma\xi} - 2(p_1\cdot p_2)p_1^\sigma p_2^\xi \eta^{\eta \lambda}
                +2 p_1^\lambda p_1^\sigma p_2^\xi p_2^\eta \Bigg) \Bigg].
		\end{eqn}

\section{\label{sec:scalars} Correlation functions with scalar fields coupled to gravity}

In this section we take advantage of the machinery that we have developed to revisit the gravitational corrections to the mass of a scalar particle, showing that such corrections vanish at one-loop order.  We also revisit our NLO calculation of the curvature and volume correlation functions, including here the contributions of $N_s$ minimally coupled, massless, real scalar fields.

\subsection{The scalar field mass correction}

The correction to the mass of a scalar particle can be obtained from its two-point function in the following standard way.
The Fourier transform of the scalar two-point correlation function can be written 
\begin{eqn}
			\int\dd[4]{x} \ev{\phi(x) \phi(y)} \ee^{- \ii p(x-y)}
				&= 
					\begin{tikzpicture}[baseline=(base)]
    				\begin{feynman}
    					\vertex (left);
						\vertex (base) at ($(left) + (0,-0.09cm)$);
						\vertex (right) at ($(left) + (1.5cm,0)$);			
    					\diagram*{
    						(left) -- (right);
    					};
    				\end{feynman}
    				\end{tikzpicture}
				+
					\begin{tikzpicture}[baseline=(base)]
    				\begin{feynman}
    					\vertex (left);
						\vertex (base) at ($(left) + (0,-0.09cm)$);
						\vertex[blob] (center) at ($(left) + (1cm,0)$) {{1PI}};
						\vertex (right) at ($(left) + (2cm,0)$);			
    					\diagram*{
    						(left) -- (center) -- (right);
    					};
    				\end{feynman}
    				\end{tikzpicture}
				+
					\begin{tikzpicture}[baseline=(base)]
    				\begin{feynman}
    					\vertex (left);
						\vertex (base) at ($(left) + (0,-0.09cm)$);
						\vertex[blob] (center) at ($(left) + (1cm,0)$) {{1PI}};
						\vertex[blob] (center2) at ($(left) + (2cm,0)$) {{1PI}};
						\vertex (right) at ($(left) + (3cm,0)$);			
    					\diagram*{
    						(left) -- (center) -- (center2) -- (right);
    					};
    				\end{feynman}
    				\end{tikzpicture}
				+ \ldots
		\\
				&= \ii D(p) + \big( \ii D(p) \big) \big( - \ii \Sigma(p) \big) \big( \ii D(p) \big)
					+ \big( \ii D(p) \big) \big( - \ii \Sigma(p) \big) \big( \ii D(p) \big)
						\big( - \ii \Sigma(p) \big) \big( \ii D(p) \big)
					+ \ldots
		\\
				&= \ii D(p) \sum_{n=0}^\infty \big( \Sigma D(p) \big)^n
				= \frac{\ii D(p)}{1 - \Sigma D(p)}
				= \frac{\ii}{D(p)^{-1} - \Sigma},
		\end{eqn}
where 1PI is a one-particle irreducible insertion, and the sum of the geometric series leads to a correction to the propagator parameterized by $\Sigma$.  The pole mass $m$ is then defined as the value of $p^2$ at which the denominator is zero:
		\begin{eqn}
		\label{eq:pole-mass-condition-1}
			0
				= \big( p^2 - m^2 - \Sigma \big)_{p^2 = m^2}.
		\end{eqn}

The diagrams arising from gravitational corrections to the scalar field propagator at one-loop order are
\begin{eqn} \label{eq:sigma}
			- \ii \Sigma
				&= 
					\begin{tikzpicture}[baseline=(base)]
    				\begin{feynman}
    					\vertex (left);
						\vertex (base) at ($(left) + (0,-0.09cm)$);
						\vertex (v1) at ($(left) + (0.5cm,0)$);
						\vertex (v2) at ($(left) + (1.5cm,0)$);
						\vertex (right) at ($(left) + (2cm,0)$);			
    					\diagram*{
    						(left) -- (v1) -- (v2) -- (right);
							(v1) --[half left, boson] (v2)
    					};
    				\end{feynman}
    				\end{tikzpicture} +
                    \begin{tikzpicture}[baseline=(base)]
    				\begin{feynman}
    					\vertex (left);
						\vertex (base) at ($(left) + (0,-0.09cm)$);
						\vertex (v1) at ($(left) + (1cm,0)$);
						\vertex (v2) at ($(left) + (1,1cm)$);
						\vertex (right) at ($(left) + (2cm,0)$);			
    					\diagram*{
    						(left) -- (v1) -- (right);
							(v1) --[out=110, in=180, boson] (v2);
							(v1) --[out=70, in=0, boson] (v2);
    					};
    				\end{feynman}
    				\end{tikzpicture} + 
                    \begin{tikzpicture}[baseline=(base)]
    				\begin{feynman}
    					\vertex (left);
						\vertex (base) at ($(left) + (0,-0.09cm)$);
						\vertex (v1) at ($(left) + (1cm,0)$);
						\vertex (v2) at ($(left) + (1cm,0.5cm)$);
						\vertex (v3) at ($(left) + (1cm, 1cm)$);
						\vertex (right) at ($(left) + (2cm,0)$);			
    					\diagram*{
    						(left) -- (v1) -- (right);
							(v1) --[boson] (v2);
							(v2) --[half left, boson] (v3) --[half left, boson] (v2);
    					};
    				\end{feynman}
    				\end{tikzpicture} +
                    \begin{tikzpicture}[baseline=(base)]
    				\begin{feynman}
    					\vertex (left);
						\vertex (base) at ($(left) + (0,-0.09cm)$);
						\vertex (v1) at ($(left) + (1cm,0)$);
						\vertex (v2) at ($(left) + (1cm,0.5cm)$);
						\vertex (v3) at ($(left) + (1cm, 1cm)$);
						\vertex (right) at ($(left) + (2cm,0)$);			
    					\diagram*{
    						(left) -- (v1) -- (right);
							(v1) --[boson] (v2);
							(v2) --[half left, scalar] (v3) --[half left, scalar] (v2);
    					};
    				\end{feynman}
    				\end{tikzpicture} + 
                    \begin{tikzpicture}[baseline=(base)]
    				\begin{feynman}
    					\vertex (left);
						\vertex (base) at ($(left) + (0,-0.09cm)$);
						\vertex (v1) at ($(left) + (1cm,0)$);
						\vertex (v2) at ($(left) + (1cm,0.5cm)$);
						\vertex (v3) at ($(left) + (1cm, 1cm)$);
						\vertex (right) at ($(left) + (2cm,0)$);			
    					\diagram*{
    						(left) -- (v1) -- (right);
							(v1) --[boson] (v2);
							(v2) --[half left] (v3) --[half left] (v2);
    					};
    				\end{feynman}
    				\end{tikzpicture}.
\end{eqn}
The second diagram is a tadpole with a massless particle in the loop, and thus vanishes.  The third and fourth also have massless tadpole loops, but the graviton leg with vanishing momentum leads to a slight complication.  The exactly vanishing 4-momentum in that graviton propagator denominator leads to a divergence regulated by the $i \varepsilon$ appearing in the graviton propagator denominator.  The tadpole integrals over massless particles again vanish identically, and these integrals are to be performed before the $i \varepsilon \rightarrow 0$ limit is taken.  Thus, the third and fourth diagrams also vanish.  The fifth diagram has a massive scalar in the tadpole loop, so that integral does not automatically vanish.  Once again, the massless graviton in the diagram carries exactly zero momentum, with the divergence regulated by the $i \varepsilon$ in the graviton propagator denominator.  The divergence of the scalar tadpole diagram is canceled by a counterterm insertion of the cosmological constant with the counterterm insertion taking the place of the scalar loop \cite{Frob:2017lnt}.  Thus, diagram five, when combined together with a corresponding counterterm insertion, also leads to a vanishing contribution.  It remains to evaluate the first diagram in this expression.

The first diagram in Eq.~(\ref{eq:sigma}), upon taking $p^2 \rightarrow m^2$, yields
\begin{eqn}
		\label{eq:general-gauge-self-energy-PaVes}
			i \Sigma
				&=  \kappa^2 \Bigg(
					- \sfrac{1}{2} m^2 A_0(m^2)
					+ \frac{d-3}{d-2} m^4 B_0(m^2, 0, m^2)
				\Bigg),
		\end{eqn}
where the Passarino-Veltman integrals \cite{Passarino:1978jh}, reviewed in more detail in Appendix \ref{App:PV}, are
		\begin{eqn}
			A_0(m^2)
				= \frac{i m^2}{16 \pi^2}
					\Bigg\{ \frac{1}{\varepsilon} -\gamma +\ln{(4\pi)} + 1
						- \ln \Bigg( \frac{m^2}{\mu^2} \Bigg)
						+ {\cal O}(\varepsilon) \Bigg\},
		\end{eqn}
and
		\begin{eqn} \label{eq:PV_B0}
			B_0(m^2, 0, m^2)
				&= \frac{i}{16 \pi^2} \Bigg\{ \frac{1}{\varepsilon}-\gamma +\ln{(4\pi)} + 2 - \ln( \frac{m^2}{\mu^2})  \Bigg\},
		\end{eqn}
with $\mu^2$ introduced as an ultraviolet cut-off scale to make the logarithms dimensionless, and with $\varepsilon = \frac{1}{2}(4 - d)$ appearing in the divergent pole.  Note that Eq.~(\ref{eq:general-gauge-self-energy-PaVes}) is independent of the gauge parameters $\alpha$ and $\beta$, as one would expect for a mass correction.  Also note that we have kept the explicit $d$ dependence of the graviton propagator given in Eq.~(\ref{eq:graviton_propagator_d_dim}) throughout the calculation, so that the full $d$ dependence of the result in Eq.~(\ref{eq:general-gauge-self-energy-PaVes}) remains explicit.  This is particularly important, given the $1/\varepsilon$ poles in the Passarino-Veltman integrals appearing here and the way they can alter the finite residual term.
	Expanding the $d$-dependent factor in Eq.~(\ref{eq:general-gauge-self-energy-PaVes}) with respect to the $\varepsilon$ pole yields
		\begin{eqn}
			\frac{d-3}{d-2}
				&= \frac{1}{2} - \frac{1}{2} \varepsilon + {\cal O}(\varepsilon^2).
		\end{eqn}
	Combining all of the above leads to the vanishing of the self-energy diagram,
		\begin{eqn}
			\Sigma
				&= 0.
		\end{eqn}
Thus, the gravitational corrections to the scalar mass completely vanish through one-loop order.  This differs from the result of \cite{Smit:2021lyq}, where the explicit $d$ dependence in the graviton propagator was neglected.  If we neglect the $d$ dependence in the graviton propagator, simply setting $d=4$, we get the same answer as \cite{Smit:2021lyq}, which also turns out to be independent of the gauge parameters $\alpha$ and $\beta$.  However, we emphasize that to correctly apply dimensional regularization, the $d$-dimensional graviton propagator should be used in the loop integral.

\subsection{Scalar loop contributions to gravity correlation functions}

We revisit the curvature and volume correlation functions calculated through one-loop order in \cite{Laiho:2025kse}, where we add an arbitrary number of minimally coupled, massless, real scalar fields.   

\subsubsection{\label{curvature_1loop} Curvature correlation function at one-loop}

At tree-level, the scalars do not contribute to the correlation functions considered in \cite{Laiho:2025kse}.
At one-loop order, we must add to the pure gravity diagrams evaluated in \cite{Laiho:2025kse} the following diagram
\bea \label{eq:RR_diagramPhi}  \begin{tikzpicture}[baseline=(b.base)]
    		\begin{feynman}
    			\vertex [dot] (v1) {};
				\vertex at ($(v1) + (1cm, 0)$) (v3);
                    \vertex at ($(v1) + (2cm, 0)$) (v4);
				\vertex [dot] at ($(v1) + (3cm, 0)$) (v2) {};
    			\diagram*{
                        (v1) --[boson, momentum = $q$] (v3),
    				     (v4)  --[half left, momentum = $\ell$] (v3)
                              --[half left, momentum = $\ell + q$] (v4) 
                             --[boson, momentum = $q$] (v2) 
    			};
    		\end{feynman}
    	\end{tikzpicture}	  = \frac{N_s}{2}E_h^{\mu \nu}(q)\Delta_{\mu \nu \eta \lambda}(q) \int \frac{d^d \ell}{(2\pi)^d} \Bigg[
                V_{\phi^2 h}^{\eta \lambda}(\ell+q,-\ell)D(\ell+q)
                D(\ell) V_{\phi^2 h}^{\rho \sigma}(-\ell-q,\ell) \Bigg]
              \nonumber   \\
                \times\Delta_{\rho \sigma \varepsilon \gamma}(q) E_h^{\varepsilon \gamma}(q), \ \ \ \ \ \ \ \ \ 
\eea
where $N_s$ is the number of real scalar fields included in the theory.  Denoting the one-loop ${\cal O}(p^2)$ scalar contribution as $i A_{\cal R}^{{\rm one-loop},\phi}$, the evaluation of the above diagram leads to the result
\bea  i A_{\cal R}^{{\rm one-loop},\phi} = -\frac{\kappa^4}{32}N_s q^4 B_0\big(q^2,0,0\big).
\eea
Note that this expression is gauge-invariant, as it must be, since $N_s$ can be chosen arbitrarily in the effective theory, and there are no other non-vanishing contributions from scalar fields at this order that could cancel a residual gauge dependence.  (We ignore the vanishing tadpoles featuring massless scalar loops.)  Taking the expression for the Passarino-Veltman integral $B_0$ from Appendix~\ref{App:PV}, we have
\bea \label{eq:ARp4phi}  i A_{{\cal R}}^{{\rm one-loop},\phi} = \frac{i\kappa^4}{512\pi^2}N_s q^4 \ln(-q^2) + {\rm local \ terms},
\eea
where the local terms are analytic terms proportional to $q^4$.  The local terms lead to (derivatives of) delta functions upon Fourier transformation to position space, and can be ignored for our purposes.  

Taking the Fourier transform of the first term in Eq.~(\ref{eq:ARp4phi}) using a result from Appendix~\ref{App:Fourier}, we find
\bea  {\cal F}\Bigg(iA_{\cal R}^{{\rm one-loop},\phi}\Bigg) = \frac{3N_s\kappa^4}{8\pi^4 x^8},
\eea
A straightforward Euclidean continuation of this result leads to
\bea {\cal F}\Bigg(iA_{\cal R}^{{\rm one-loop},\phi}\Bigg) \rightarrow \frac{3N_s\kappa^4}{8\pi^4 x_E^8} = \frac{384 N_s G^2}{\pi^2 x_E^8},
\eea
where the second expression is rewritten in terms of Newton's constant.

\subsubsection{\label{volume_1loop} Volume correlation function at one-loop}

The volume correlation function may be calculated from a diagram similar to that of Eq.~(\ref{eq:RR_diagramPhi}), but with the curvature vertices replaced by the sum of the standard one-leg volume vertex, Eq.~(\ref{eq:onelegV}), and the corresponding one-leg coordinate correction vertex, Eq.~(\ref{eq:onelegV_CC}).  Evaluating this diagram leads to the result
\bea\label{eq:oneloop_V_phi}  i A_{{\cal G}}^{{\rm one-loop},\phi} = \frac{i\kappa^4}{512\pi^2}N_s \ln(-q^2) + {\rm local \ terms},
\eea
where again the local terms are not given explicitly, since they Fourier transform to a four-dimensional delta function in position space.  This expression can also be obtained using the method of \cite{Laiho:2025kse}, where we observed that the counterterms contributing to the volume and curvature correlation functions are the same, and thus the one-loop logarithmic contribution of one of these correlators can be determined, given the other.  Since the introduction of scalar fields does not change the local operators that contribute at NLO needed to cancel the one-loop divergences (only the coefficients of their poles in $\varepsilon$ change), the same argument applies here.  We thus expect that the one-loop scalar contribution to the volume correlator should match that of the curvature correlator once we divide out a factor of $q^4$ in the curvature correlator, just as in the pure gravity case.  The explicit one-loop expression for the scalar contribution to the volume correlator that we compute here agrees with this expectation, as can be seen from a comparison of Eqs.~(\ref{eq:ARp4phi}) and (\ref{eq:oneloop_V_phi}). 

Taking the Fourier transform of Eq.~(\ref{eq:oneloop_V_phi}) using a result from Appendix~\ref{App:Fourier}, we find
\bea  {\cal F}\Bigg(iA_{\cal G}^{{\rm one-loop},\phi}\Bigg) = \frac{N_s\kappa^4}{512\pi^4 x^4}.
\eea
The Euclidean continuation of this leads to
\bea {\cal F}\Bigg(iA_{\cal G}^{{\rm one-loop},\phi}\Bigg) \rightarrow \frac{N_s\kappa^4}{512\pi^4 x_E^4} = \frac{2 N_s G^2}{\pi^2 x_E^4},
\eea
where again the second expression is rewritten in terms of Newton's constant.

\section{\label{sec:partialNNLO} One-loop $R^2$, Weyl-squared, and Gauss-Bonnet insertions to correlation functions}

We are interested in the lowest order non-vanishing contributions of the ${\cal O}(R^2)$ operators to our correlation functions (outside of contact terms), which appear first in one-loop diagram insertions at NNLO.  For the purposes of this calculation we also need to consider the ${\cal O}(R^3)$ operator insertions at tree-level, as well as the tree-level double insertions of the ${\cal O}(R^2)$ operators.  These tree-level diagrams are needed to relate the curvature and volume correlation functions so that we need to calculate only the curvature correlator explicitly.  When including scalar fields in the effective theory, additional one-loop diagrams with higher derivative scalar-gravity operator insertions must also be included to the same order.  To obtain a complete NNLO calculation, we would also require the insertions of the Einstein-Hilbert action at two-loop order, but this is beyond the scope of the present work, as discussed above.  

\subsection{Pure gravity}

We begin with the NNLO contributions within pure gravity.

\subsubsection{Tree-level ${\cal O}(p^6)$ contributions}

The single tree-level insertions of the ${\cal O}(R^3)$ operators in the curvature correlation function lead to the diagram
\bea\label{eq:Rtree_single} \begin{tikzpicture}[baseline=(b.base)]
    		\begin{feynman}
    			\vertex [dot] (v1) {};
				\vertex [square dot] at ($(v1) + (1cm, 0)$) (b) {};
				\vertex [dot] at ($(v1) + (2cm, 0)$) (v2) {};
    			\diagram*{
    				(v1) --[boson, momentum = $q$] (b)
                             --[boson, momentum = $q$] (v2)
    			};
    		\end{feynman}
    	\end{tikzpicture}	
        =\ii {\cal A}_{{\cal R},{\rm single}}^{p^6, {\rm tree-level}} = - \frac{3\ii}{2}(3c'_1 + c'_2)\kappa^6 q^6,
\eea
where only the first two operators of Eq.~(\ref{eq:R3Lagrangian}) give non-vanishing contributions.  This expression is gauge-invariant, as it must be, given that this diagram leads to the only appearance of the new low energy constants $c'_1$ and $c'_2$, so no other terms proportional to these constants could appear to cancel any residual gauge dependence.

To this same order, we must consider double insertions of the ${\cal O}(R^2)$ operators.  These tree-level insertions lead to
\bea\label{eq:Rtree_double} \begin{tikzpicture}[baseline=(b.base)]
    		\begin{feynman}
    			\vertex [dot] (v1) {};
				\vertex [square dot] at ($(v1) + (0.667cm, 0)$) (b) {};
                \vertex [square dot] at ($(v1) + (1.333cm, 0)$) (c) {};
				\vertex [dot] at ($(v1) + (2cm, 0)$) (v2) {};
    			\diagram*{
    				(v1) --[boson, momentum = $q$] (b)
                       --[boson, momentum = $q$] (c)
                             --[boson, momentum = $q$] (v2)
    			};
    		\end{feynman}
    	\end{tikzpicture}	
        =\ii {\cal A}_{{\cal R},{\rm double}}^{p^6, {\rm tree-level}} = - \frac{27\ii}{2}c_1^2 \kappa^6 q^6,
\eea
where only the double insertion of the $\sqrt{-g}R^2$ term leads to a non-vanishing contribution.

Similar results follow for the volume correlator.  For simplicity of the presentation, we assume that the volume operator in the Feynman diagrams below includes both the standard vertex and the coordinate correction linear in $h_{\mu\nu}$.  This leads to
\bea \begin{tikzpicture}[baseline=(b.base)]
    		\begin{feynman}
    			\vertex [dot] (v1) {};
				\vertex [square dot] at ($(v1) + (1cm, 0)$) (b) {};
				\vertex [dot] at ($(v1) + (2cm, 0)$) (v2) {};
    			\diagram*{
    				(v1) --[boson, momentum = $q$] (b)
                             --[boson, momentum = $q$] (v2)
    			};
    		\end{feynman}
    	\end{tikzpicture}	
        =\ii {\cal A}_{{\cal G},{\rm single}}^{p^6, {\rm tree-level}} = - \frac{3\ii}{2}(3c'_1 + c'_2)\kappa^6 q^2,
\eea
for the single insertion of the ${\cal O}(R^3)$ operators and to
\bea \begin{tikzpicture}[baseline=(b.base)]
    		\begin{feynman}
    			\vertex [dot] (v1) {};
				\vertex [square dot] at ($(v1) + (0.667cm, 0)$) (b) {};
                \vertex [square dot] at ($(v1) + (1.333cm, 0)$) (c) {};
				\vertex [dot] at ($(v1) + (2cm, 0)$) (v2) {};
    			\diagram*{
    				(v1) --[boson, momentum = $q$] (b)
                       --[boson, momentum = $q$] (c)
                             --[boson, momentum = $q$] (v2)
    			};
    		\end{feynman}
    	\end{tikzpicture}	
        =\ii {\cal A}_{{\cal G},{\rm double}}^{p^6, {\rm tree-level}} = - \frac{27\ii}{2}c_1^2 \kappa^6 q^2,
\eea
for the double insertion of the ${\cal O}(R^2)$ operators.

As usual with local analytic terms, the Fourier transform of these contributions leads to derivatives of delta functions, which vanish away from the origin.  We may thus ignore them in our final expressions.  Nonetheless, they are useful in simplifying the calculation, as we describe in more detail in the following subsections. 

\subsubsection{$R^2$, $C^2$, and $G$ insertions to the curvature correlation function}

The full set of one-loop diagrams for the curvature correlator with either a $\sqrt{-g}R^2$, $\sqrt{-g}C^2$, or $\sqrt{-g}G$ insertion are
\bea\label{eq:RR_diagram1}  \begin{tikzpicture}[baseline=(b.base)]
    		\begin{feynman}
    			\vertex [dot] (v1) {};
				\vertex at ($(v1) + (0, -0.09cm)$) (b);
                \vertex [square dot] at ($(v1) + (1cm, 0)$) (v3) {};
				\vertex [dot] at ($(v1) + (2cm, 0)$) (v2) {};
    			\diagram*{
    				(v2) --[boson, momentum = $\ell$] (v3)
                    --[boson, momentum = $\ell$] (v1)
                             --[boson, half left, momentum = $\ell + q$] (v2) 
    			};
    		\end{feynman}
    	\end{tikzpicture}			
        = \int \frac{d^d \ell}{(2\pi)^d} \Bigg[E_{h^2}^{\mu \nu \eta \lambda}(\ell+q,-\ell)
           \Delta_{\mu \nu \rho \sigma}(\ell+q)\Delta_{\eta \lambda \delta \xi}(\ell)V_{h^2,(R^2,C^2,G)}^{\delta \xi \alpha \beta}(\ell,\ell)
           \nonumber   \\
                \times\Delta_{\alpha \beta \gamma \varepsilon}(\ell) E_{h^2}^{\gamma \varepsilon \rho \sigma}(\ell,-\ell-q) \Bigg],
\eea
\bea \label{eq:RR_diagram2} \begin{tikzpicture}[baseline=(b.base)]
    		\begin{feynman}
    			\vertex [dot] (v1) {};
				\vertex at ($(v1) + (1.8cm, 0)$) (v3);
                \vertex [square dot] at ($(v1) + (2.4cm, 0)$) (v4) {};
				\vertex [dot] at ($(v1) + (3cm, 0)$) (v2) {};
    			\diagram*{
    				(v3) --[boson, momentum = $\ell$] (v1) 
                             --[boson, half left, momentum = $\ell + q$] (v3) 
                             --[boson, momentum' = $q$] (v4) 
                             --[boson, momentum' = $q$] (v2) 
    			};
    		\end{feynman}
    	\end{tikzpicture}			
          = \int \frac{d^d \ell}{(2\pi)^d} \Bigg[E_{h^2}^{\mu \nu \eta \lambda}(\ell+q,-\ell)
            \Delta_{\mu \nu \rho \sigma}(\ell+q)\Delta_{\eta \lambda \alpha \beta}(\ell)V_{h^3}^{\alpha \beta \rho \sigma \delta \xi}(\ell,-\ell-q,q) \Bigg]\nonumber   \\
                \times\Delta_{\delta \xi \varepsilon \gamma}(q) 
            V_{h^2,(R^2,C^2,G)}^{\varepsilon \gamma \zeta \psi}(q,q)\Delta_{\zeta \psi \phi \chi}(q) E_h^{\phi \chi}(q),
\eea
\bea \label{eq:RR_diagram3} \begin{tikzpicture}[baseline=(b.base)]
    		\begin{feynman}
    			\vertex [dot] (v1) {};
				\vertex [square dot] at ($(v1) + (1.5cm, 0)$) (v3) {};
				\vertex [dot] at ($(v1) + (2.5cm, 0)$) (v2) {};
    			\diagram*{
    				(v3) --[boson, momentum = $\ell$] (v1) 
                             --[boson, half left, momentum = $\ell + q$] (v3) 
                             --[boson, momentum' = $q$] (v2) 
    			};
    		\end{feynman}
    	\end{tikzpicture}			
          = \int \frac{d^d \ell}{(2\pi)^d} \Bigg[E_{h^2}^{\mu \nu \eta \lambda}(\ell+q,-\ell)
            \Delta_{\mu \nu \rho \sigma}(\ell+q)\Delta_{\eta \lambda \alpha \beta}(\ell)V_{h^3,(R^2,C^2,G)}^{\alpha \beta \rho \sigma \delta \xi}(\ell,-\ell-q,q) \Bigg]\nonumber   \\
                \times\Delta_{\delta \xi \varepsilon \gamma}(q)E_h^{\varepsilon \gamma}(q),
\eea
\bea \label{eq:RR_diagram4} \begin{tikzpicture}[baseline=(b.base)]
    		\begin{feynman}
    			\vertex [dot] (v1) {};
                \vertex [square dot] at ($(v1) + (0.75cm, 0)$) (v4) {};
				\vertex at ($(v1) + (1.5cm, 0)$) (v3);
				\vertex [dot] at ($(v1) + (2.5cm, 0)$) (v2) {};
    			\diagram*{
                     (v3)  --[boson, momentum = $\ell$] (v4) 
    				 --[boson, momentum = $\ell$] (v1) 
                             --[boson, half left, momentum = $\ell + q$] (v3) 
                             --[boson, momentum' = $q$] (v2) 
    			};
    		\end{feynman}
    	\end{tikzpicture}			
          = 2\int \frac{d^d \ell}{(2\pi)^d} \Bigg[E_{h^2}^{\mu \nu \eta \lambda}(\ell+q,-\ell)
            \Delta_{\mu \nu \rho \sigma}(\ell+q)\Delta_{\eta \lambda \alpha \beta}(\ell)V_{h^2,(R^2,C^2,G)}^{\alpha \beta \delta \xi}(\ell,\ell) \Delta_{\delta \xi \varepsilon \gamma}(\ell)\nonumber   \\
                \times V_{h^3}^{\varepsilon \gamma \rho \sigma \zeta \psi}(\ell,-\ell-q,q) \Bigg]\Delta_{\zeta \psi \phi \chi}(q)E_h^{\phi \chi}(q),
\eea
\bea \label{eq:RR_diagram6}  \begin{tikzpicture}[baseline=(b.base)]
    		\begin{feynman}
    			\vertex [dot] (v1) {};
				\vertex at ($(v1) + (0.7cm, 0)$) (v3);
                    \vertex at ($(v1) + (2.3cm, 0)$) (v4);
                    \vertex [square dot] at ($(v1) + (1.5cm, 0)$) (v5) {};
				\vertex [dot] at ($(v1) + (3cm, 0)$) (v2) {};
    			\diagram*{
                        (v1) --[boson, momentum = $q$] (v3),
    				     (v3)  --[boson, half left, momentum = $\ell + q$] (v4)
                              --[boson, momentum = $\ell$] (v5)
                              --[boson, momentum = $\ell$] (v3),
                          (v4)  --[boson, momentum = $q$] (v2) 
    			};
    		\end{feynman}
    	\end{tikzpicture}	 
          =  E_{h}^{\mu \nu}(q) \Delta_{\mu \nu \eta \lambda}(q)\int \frac{d^d \ell}{(2\pi)^d}\Bigg[
                V_{h^3}^{\eta \lambda \rho \sigma \alpha \beta}(-q,q+\ell,-\ell)
                \Delta_{\rho \sigma \delta \xi}(\ell+q)
               \nonumber \\ 
                \times \Delta_{\alpha \beta \theta \tau}(\ell)V_{h^2,(R^2,C^2,G)}^{\theta \tau \pi \omega}(\ell,\ell)
                \Delta_{\pi \omega \varepsilon \gamma}(\ell)
                V_{h^3}^{\delta \xi \varepsilon \gamma \zeta \psi}(-\ell-q,\ell,q)\Bigg]
                 \Delta_{\zeta \psi \phi \chi}(q) E_{h}^{\phi \chi}(q), \ \ \ \ \ \ \ \ \ \ 
\eea
\bea \label{eq:RR_diagram8}  \begin{tikzpicture}[baseline=(b.base)]
    		\begin{feynman}
    			\vertex [dot] (v1) {};
				\vertex at ($(v1) + (1cm, 0)$) (v3);
                    \vertex at ($(v1) + (2cm, 0)$) (v4);
                    \vertex [square dot] at ($(v1) + (2.75cm, 0)$) (v5) {};
				\vertex [dot] at ($(v1) + (3.5cm, 0)$) (v2) {};
    			\diagram*{
                        (v1) --[boson, momentum = $q$] (v3),
    				     (v4)  --[boson, half left, momentum = $\ell$] (v3)
                              --[boson, half left, momentum = $\ell + q$] (v4) 
                              --[boson, momentum = $q$] (v5) 
                             --[boson, momentum = $q$] (v2) 
    			};
    		\end{feynman}
    	\end{tikzpicture}	 
          =  E_{h}^{\mu \nu}(q) \Delta_{\mu \nu \eta \lambda}(q)\int \frac{d^d \ell}{(2\pi)^d}\Bigg[
                V_{h^3}^{\eta \lambda \rho \sigma \alpha \beta}(-q,q+\ell,-\ell)
                \Delta_{\rho \sigma \delta \xi}(\ell+q)
               \nonumber \\ 
                \times \Delta_{\alpha \beta \varepsilon \gamma}(\ell)
                V_{h^3}^{\delta \xi \varepsilon \gamma \zeta \psi}(-\ell-q,\ell,q)\Bigg]
                 \Delta_{\zeta \psi \theta \tau}(q) V_{h^2,(R^2,C^2,G)}^{\theta \tau \pi \omega}(q,q)
                 \Delta_{\pi \omega \phi \chi}(q) E_{h}^{\phi \chi}(q), \ \ \ \ \ \ \ \ \ \ \ \ \ \ 
\eea
\bea \label{eq:RR_diagram9}  \begin{tikzpicture}[baseline=(b.base)]
    		\begin{feynman}
    			\vertex [dot] (v1) {};
				\vertex at ($(v1) + (1cm, 0)$) (v3);
                    \vertex at ($(v1) + (2cm, 0)$) (v4);
                    \vertex [square dot] at ($(v1) + (2.75cm, 0)$) (v5) {};
				\vertex [dot] at ($(v1) + (3.5cm, 0)$) (v2) {};
    			\diagram*{
                        (v1) --[boson, momentum = $q$] (v3),
    				     (v4)  --[charged scalar, half left, momentum = $\ell$] (v3)
                              --[charged scalar, half left, momentum = $\ell + q$] (v4) 
                              --[boson, momentum = $q$] (v5) 
                             --[boson, momentum = $q$] (v2) 
    			};
    		\end{feynman}
    	\end{tikzpicture}	 
        = -2E_h^{\mu \nu}(q)\Delta_{\mu \nu \eta \lambda}(q) \int \frac{d^d \ell}{(2\pi)^d} \Bigg[
                V_{\bar{c}ch}^{\rho \sigma \eta \lambda}(\ell+q,-q)S^{\sigma \alpha}(\ell+q)
                S^{\rho \beta}(\ell) V_{\bar{c}ch}^{\alpha \beta \delta \xi}(\ell,q) \Bigg]
              \nonumber   \\
                \times\Delta_{\delta \xi \varepsilon \gamma}(q)V_{h^2,(R^2,C^2,G)}^{\varepsilon \gamma \zeta \psi}(q,q)
                \Delta_{\zeta \psi \phi \chi}(q) E_h^{\phi \chi}(q), \ \ \ \ \ \ \ \ \ 
\eea
\bea \label{eq:RR_diagram10}  \begin{tikzpicture}[baseline=(b.base)]
    		\begin{feynman}
    			\vertex [dot] (v1) {};
				\vertex at ($(v1) + (0.9cm, 0)$) (v3);
                    \vertex [square dot] at ($(v1) + (2.1cm, 0)$) (v4) {};
				\vertex [dot] at ($(v1) + (3cm, 0)$) (v2) {};
    			\diagram*{
                        (v1) --[boson, momentum = $q$] (v3),
    				     (v4)  --[boson, half left, momentum = $\ell$] (v3)
                              --[boson, half left, momentum = $\ell + q$] (v4) 
                             --[boson, momentum = $q$] (v2) 
    			};
    		\end{feynman}
    	\end{tikzpicture}	 
          = E_{h}^{\mu \nu}(q) \Delta_{\mu \nu \eta \lambda}(q)\int \frac{d^d \ell}{(2\pi)^d}\Bigg[
                V_{h^3}^{\eta \lambda \rho \sigma \alpha \beta}(-q,q+\ell,-\ell)
                \Delta_{\rho \sigma \delta \xi}(\ell+q)
               \nonumber \\ 
                \times \Delta_{\alpha \beta \varepsilon \gamma}(\ell)
                V_{h^3, (R^2,C^2,G)}^{\delta \xi \varepsilon \gamma \zeta \psi}(-\ell-q,\ell,q)\Bigg]
                 \Delta_{\zeta \psi \phi \chi}(q) E_{h}^{\phi \chi}(q), \ \ \ \ \ \ \ \ \ \ \ \ \ \ 
\eea
\bea\label{eq:RR_diagram11}  \begin{tikzpicture}[baseline=(b.base)]
    		\begin{feynman}
    			\vertex [crossed dot] (v1) {};
				\vertex at ($(v1) + (0, -0.09cm)$) (b);
                \vertex [square dot] at ($(v1) + (1cm, 0)$) (v3) {};
				\vertex [crossed dot] at ($(v1) + (2cm, 0)$) (v2) {};
    			\diagram*{
    				(v2) --[boson, momentum = $\ell$] (v3)
                    --[boson, momentum = $\ell$] (v1)
                             --[boson, half left, momentum = $\ell + q$] (v2) 
    			};
    		\end{feynman}
    	\end{tikzpicture}			
        = \int \frac{d^d \ell}{(2\pi)^d} \Bigg[\tilde{E}_{h^2}^{\mu \nu \eta \lambda}(\ell+q,-\ell)
           \Delta_{\mu \nu \rho \sigma}(\ell+q)\Delta_{\eta \lambda \delta \xi}(\ell)V_{h^2,(R^2,C^2,G)}^{\delta \xi \alpha \beta}(\ell,\ell)
           \nonumber   \\
                \times\Delta_{\alpha \beta \gamma \varepsilon}(\ell) \tilde{E}_{h^2}^{\gamma \varepsilon \rho \sigma}(\ell,-\ell-q) \Bigg],
\eea
\bea\label{eq:RR_diagram12}  \begin{tikzpicture}[baseline=(b.base)]
    		\begin{feynman}
    			\vertex [crossed dot] (v1) {};
				\vertex at ($(v1) + (0, -0.09cm)$) (b);
                \vertex [square dot] at ($(v1) + (1cm, 0)$) (v3) {};
				\vertex [dot] at ($(v1) + (2cm, 0)$) (v2) {};
    			\diagram*{
    				(v2) --[boson, momentum = $\ell$] (v3)
                    --[boson, momentum = $\ell$] (v1)
                             --[boson, half left, momentum = $\ell + q$] (v2) 
    			};
    		\end{feynman}
    	\end{tikzpicture}			
        = 2\int \frac{d^d \ell}{(2\pi)^d} \Bigg[\tilde{E}_{h^2}^{\mu \nu \eta \lambda}(\ell+q,-\ell)
           \Delta_{\mu \nu \rho \sigma}(\ell+q)\Delta_{\eta \lambda \delta \xi}(\ell)V_{h^2,(R^2,C^2,G)}^{\delta \xi \alpha \beta}(\ell,\ell)
           \nonumber   \\
                \times\Delta_{\alpha \beta \gamma \varepsilon}(\ell) E_{h^2}^{\gamma \varepsilon \rho \sigma}(\ell,-\ell-q) \Bigg],
\eea
\bea \label{eq:RR_diagram13} \begin{tikzpicture}[baseline=(b.base)]
    		\begin{feynman}
    			\vertex [crossed dot] (v1) {};
                \vertex [square dot] at ($(v1) + (0.75cm, 0)$) (v4) {};
				\vertex at ($(v1) + (1.5cm, 0)$) (v3);
				\vertex [dot] at ($(v1) + (2.5cm, 0)$) (v2) {};
    			\diagram*{
                     (v3)  --[boson, momentum = $\ell$] (v4) 
    				 --[boson, momentum = $\ell$] (v1) 
                             --[boson, half left, momentum = $\ell + q$] (v3) 
                             --[boson, momentum' = $q$] (v2) 
    			};
    		\end{feynman}
    	\end{tikzpicture}			
          = 2\int \frac{d^d \ell}{(2\pi)^d} \Bigg[\tilde{E}_{h^2}^{\mu \nu \eta \lambda}(\ell+q,-\ell)
            \Delta_{\mu \nu \rho \sigma}(\ell+q)\Delta_{\eta \lambda \alpha \beta}(\ell)V_{h^2,(R^2,C^2,G)}^{\alpha \beta \delta \xi}(\ell,\ell) \Delta_{\delta \xi \varepsilon \gamma}(\ell)\nonumber   \\
                \times V_{h^3}^{\varepsilon \gamma \rho \sigma \zeta \psi}(\ell,-\ell-q,q) \Bigg]\Delta_{\zeta \psi \phi \chi}(q)E_h^{\phi \chi}(q),
\eea

\bea \label{eq:RR_diagram14} \begin{tikzpicture}[baseline=(b.base)]
    		\begin{feynman}
    			\vertex [crossed dot] (v1) {};
				\vertex at ($(v1) + (1.8cm, 0)$) (v3);
                \vertex [square dot] at ($(v1) + (2.4cm, 0)$) (v4) {};
				\vertex [dot] at ($(v1) + (3cm, 0)$) (v2) {};
    			\diagram*{
    				(v3) --[boson, momentum = $\ell$] (v1) 
                             --[boson, half left, momentum = $\ell + q$] (v3) 
                             --[boson, momentum' = $q$] (v4) 
                             --[boson, momentum' = $q$] (v2) 
    			};
    		\end{feynman}
    	\end{tikzpicture}			
          = \int \frac{d^d \ell}{(2\pi)^d} \Bigg[\tilde{E}_{h^2}^{\mu \nu \eta \lambda}(\ell+q,-\ell)
            \Delta_{\mu \nu \rho \sigma}(\ell+q)\Delta_{\eta \lambda \alpha \beta}(\ell)V_{h^3}^{\alpha \beta \rho \sigma \delta \xi}(\ell,-\ell-q,q) \Bigg]\nonumber   \\
                \times\Delta_{\delta \xi \varepsilon \gamma}(q) 
            V_{h^2,(R^2,C^2,G)}^{\varepsilon \gamma \zeta \psi}(q,q)\Delta_{\zeta \psi \phi \chi}(q) E_h^{\phi \chi}(q),
\eea

\bea \label{eq:RR_diagram15} \begin{tikzpicture}[baseline=(b.base)]
    		\begin{feynman}
    			\vertex [crossed dot] (v1) {};
				\vertex [square dot] at ($(v1) + (1.5cm, 0)$) (v3) {};
				\vertex [dot] at ($(v1) + (2.5cm, 0)$) (v2) {};
    			\diagram*{
    				(v3) --[boson, momentum = $\ell$] (v1) 
                             --[boson, half left, momentum = $\ell + q$] (v3) 
                             --[boson, momentum' = $q$] (v2) 
    			};
    		\end{feynman}
    	\end{tikzpicture}			
          = \int \frac{d^d \ell}{(2\pi)^d} \Bigg[\tilde{E}_{h^2}^{\mu \nu \eta \lambda}(\ell+q,-\ell)
            \Delta_{\mu \nu \rho \sigma}(\ell+q)\Delta_{\eta \lambda \alpha \beta}(\ell)V_{h^3,(R^2,C^2,G)}^{\alpha \beta \rho \sigma \delta \xi}(\ell,-\ell-q,q) \Bigg]\nonumber   \\
                \times\Delta_{\delta \xi \varepsilon \gamma}(q)E_h^{\varepsilon \gamma}(q),
\eea
\bea \label{eq:RR_diagram16} \begin{tikzpicture}[baseline=(b.base)]
    		\begin{feynman}
    			\vertex [crossed dot] (v1) {};
				\vertex [dot] at ($(v1) + (2cm, 0)$) (v2) {};
                \vertex [square dot] at ($(v1) + (0, 1.5cm)$) (v3) {};
    			\diagram*{
    				v1 --[boson, out=55, in=125, loop, min distance=2.5cm, momentum'={[arrow shorten=0.15mm,arrow distance=3mm]\(\ell\)}] v1 
                             --[boson, momentum' = $q$] (v2) 
    			};
    		\end{feynman}
    	\end{tikzpicture}		
          = \int \frac{d^d \ell}{(2\pi)^d}\Bigg[\tilde{E}_{h^3}^{\mu \nu \eta \lambda \rho \sigma}(\ell,-\ell,q)
                \Delta_{\mu \nu \alpha \beta}(\ell) V_{h^2,(R^2,C^2,G)}^{\alpha \beta \delta \xi}(\ell,\ell) 
                \Delta_{\delta \xi \eta \lambda}(\ell) \Bigg]\nonumber   \\
                \times \Delta_{\rho \sigma \phi \chi}(q) E_h^{\phi \chi}(q),
\eea
\bea \label{eq:RR_diagram17} \begin{tikzpicture}[baseline=(b.base)]
    		\begin{feynman}
    			\vertex [crossed dot] (v1) {};
				\vertex [dot] at ($(v1) + (2cm, 0)$) (v2) {};
                \vertex [square dot] at ($(v1) + (1cm, 0)$) (v3) {};
    			\diagram*{
    				v1 --[boson, out=55, in=125, loop, min distance=2.5cm, momentum'={[arrow shorten=0.15mm,arrow distance=3mm]\(\ell\)}] v1 
                             --[boson, momentum' = $q$] (v3) 
                             --[boson, momentum' = $q$] (v2) 
    			};
    		\end{feynman}
    	\end{tikzpicture}		
          = \int \frac{d^d \ell}{(2\pi)^d}\Bigg[\tilde{E}_{h^3}^{\mu \nu \eta \lambda \rho \sigma}(\ell,-\ell,q)
                \Delta_{\mu \nu \eta \lambda}(\ell) \Bigg] \Delta_{\rho \sigma \alpha \beta}(q)
                V_{h^2,(R^2,C^2,G)}^{\alpha \beta \zeta \psi}(q,q)\nonumber   \\
                \times\Delta_{\zeta \psi \phi \chi}(q) E_h^{\phi \chi}(q),
\eea
where the vertices and propagators in the above equations are given in Sec.~\ref{sec:Feyn}, $q$ is the external momentum, and $\ell$ is the loop momentum.  The diagrams given by Eqs.~(\ref{eq:RR_diagram1}-\ref{eq:RR_diagram10}) are the standard field theory diagrams, and Eqs.~(\ref{eq:RR_diagram11}-\ref{eq:RR_diagram17}) are those involving the coordinate corrections.  Note that Eq.~(\ref{eq:RR_diagram17}) is a tadpole diagram with a (massless) graviton in the loop, and our usual intuition is that this diagram must vanish.  However, the coordinate correction vertex is non-local, with multiple scalar propagators appearing as part of the vertex itself. The tadpole diagram of Eq.~(\ref{eq:RR_diagram17}) contains coordinate corrections at second order, so that the scalar propagators can introduce a non-trivial momentum flow. In this case, that non-trivial flow leads to a non-vanishing contribution that must be included for the final result to be gauge invariant.  Tadpole diagrams where the tadpole loop is not attached to a coordinate correction vertex do vanish identically; we omit these diagrams here.  Other tadpole-like diagrams, with an insertion of a two-leg ${\cal O}(R^2)$ vertex inside the loop, also vanish, since the expressions for the loop integrals contain only the loop-momentum in the propagator denominators.  We omit such diagrams here, except when the tadpole-like loop lives on the coordinate correction vertex of the external operator, as in Eq.~(\ref{eq:RR_diagram16}).  We are careful to include factors of two associated with the symmetry factors of the diagrams, as well as for the mirror factors of the diagrams with an additional reflected counterpart that is not pictured.

Given the complexity of the graviton propagator in the general de Donder gauge, as well as the very lengthy three-graviton vertices, diagrams with internal graviton loops have several tens of thousands of terms at an intermediate stage of the calculation, requiring the use of a computer algebra package, in our case the {\sc FeynCalc} package \cite{Mertig:1990an, Shtabovenko:2016sxi, Shtabovenko:2020gxv} for {\sc Mathematica}.  {\sc FeynCalc} performs a tensor decomposition to reduce the expression of a one-loop Feynman diagram to a set of scalar basis integrals, the Passarino-Veltman integrals \cite{Passarino:1978jh}, reviewed in Appendix \ref{App:PV}.  Although the loops in the above diagrams have at most three vertices, and thus three propagators, in the generalized de Donder gauge there are terms in the graviton propagator with powers of momentum in the denominator up to $p^6$.  Our calculations show that there can be contributions from Passarino-Veltman integrals up to and including $F_0$ from individual diagrams.

Here we quote only results that give expressions of the form $c_i q^{6} \ln(-q^2)$.  There are additional evanescent contributions that can arise when the $1/\varepsilon$ poles in the $c_i$ counterterms cancel against terms proportional to $d-4$ in the coefficients of the loop integrals, but these do not depend on the renormalized $c_i$, so we group them with the unknown 2-loop contributions, since they would depend only on $G$.  The $1/\varepsilon$ poles from the one-loop integrals might also cancel against $d-4$ dependence in the coefficients of the loop integrals.  These terms would be proportional to the $c_i$, but they would not contain the logarithmic term arising from the loop integral, so they would lead to analytic terms that only contribute to the contact terms upon carrying out the Fourier transform to position space.  Thus, we ignore these possible evanescent contributions and focus on the nonanalytic terms proportional to the $c_i$.   

The result for the sum of the standard field theory diagrams that have an insertion of the $\sqrt{-g}R^2$ operator is
\bea  i A_{{\cal R}, \rm stand}^{{\rm one-loop},R^2} = \frac{3\beta c_1\kappa^6 q^6}{4(\beta-3)^3}
              \Bigg[\big(3\beta^2 +2\beta -9\big)B_0\big(q^2,0,0\big) - 3\big(\beta-1\big) q^2 C_0\big(0,q^2,q^2,0,0,0\big) \Bigg],
\eea
where it can be seen that all Passarino-Veltman integrals beyond $C_0$ cancel in this subset of diagrams.  Also, the $\alpha$ dependence cancels in a non-trivial way among the diagrams.  Some dependence on $\beta$ does remain, however, so it is clear that the standard field theory diagrams are not sufficient by themselves to yield a gauge-invariant result.  Summing the seven diagrams involving coordinate corrections, we find
\bea  i A_{{\cal R}, \rm cc}^{{\rm one-loop},R^2} = -\frac{3\beta c_1\kappa^6 q^6}{4(\beta-3)^3}
              \Bigg[\big(3\beta^2 +2\beta -9\big)B_0\big(q^2,0,0\big) - 3\big(\beta-1\big) q^2 C_0\big(0,q^2,q^2,0,0,0\big) \Bigg].
\eea
As one can see, this is the same up to a sign as the sum over the standard diagrams. Thus, the (non-evanescent contributions) of the $\sqrt{-g}R^2$ operator to the curvature correlator vanishes in one-loop insertions,
\bea  i A_{{\cal R}}^{{\rm one-loop},R^2} = 0.
\eea

The non-evanescent one-loop insertions of the Weyl-squared operator to the curvature correlator may be calculated similarly.  It turns out that the sum of standard field theory diagrams with the $\sqrt{-g}C^2$ operator insertion vanishes, though not all of the diagrams vanish individually.  All coordinate correction diagrams vanish identically, however.  This leads to the final result 
\bea  i A_{{\cal R}}^{{\rm one-loop},C^2} = 0.
\eea
A similar result holds for the non-evanescent insertions of the Gauss-Bonnet operator, where the sum of the standard field theory diagrams with a $\sqrt{-g}G$ operator insertion vanishes.  The sum of one-loop coordinate corrections with this operator insertion also vanishes, leading to the result
\bea  i A_{{\cal R}}^{{\rm one-loop},G} = 0.
\eea
This is as expected for the Gauss-Bonnet operator, since it is an evanescent operator, and we are focusing here only on the non-evanescent contributions.  As we noted above, the non-evanescent contributions are the only ones that could lead to non-analytic dependence with new low energy constants to the order we are working.  However, as we see from our results, all one-loop insertions of ${\cal O}(R^2)$ operators that could lead to the appearance of new, unknown low energy constants at NNLO vanish for the curvature correlator (up to contact terms that vanish away from the origin), at least in pure gravity.

\subsubsection{\label{sec:NNLOargument} $R^2$, $C^2$, and $G$ insertions to the volume correlation function}

We are able to extend our result to the volume correlation function to (partial) NNLO without performing an additional one-loop calculation by taking advantage of the small number of
local counter-terms available to renormalize the one- and two-loop divergences. The same linear combination
of low energy constants arising from tree-level, NNLO operator insertions appears in both correlation functions.  This can be used to obtain the needed NNLO corrections to the volume correlator in terms of those for the curvature correlator by the following argument.

Using dimensional regularization, and specializing to the $\overline{MS}$ scheme, the low energy
constants multiplying the $\sqrt{-g}R^2$, $\sqrt{-g}C^2$, and $\sqrt{-g}G$ terms in Eq. (\ref{eq:R2Lagrangian}) take the form
\bea  c_i = c_i^r + \frac{1}{16\pi^2}\left[\frac{1}{\varepsilon} - \gamma_{\rm E} + \ln{(4 \pi)} \right]\Gamma_i,
\eea
where the $1/\varepsilon$ pole is an ultra-violet divergence, and the $\Gamma_i$ are the coefficients required for the cancellation of the divergences appearing in the one-loop contributions to the correlation functions. The renormalized low energy constants $c_i^r$ are finite, but they are undetermined within the effective theory. They are scale dependent, and this scale dependence cancels against the logarithmic scale dependence that accompanies the regulated logarithmic divergences coming from loop diagrams.

At ${\cal O}(R^3)$, the coefficients $c'_i$ must cancel the two-loop insertions of the Einstein-Hilbert term and the one-loop insertions of the ${\cal O}(R^2)$ operators.  Thus, the counterterm structure of the $c'_i$ takes the schematic form
\bea  c'_i = {c'_i}^r + \frac{1}{16\pi^2}\left[\frac{\Gamma'_i}{\varepsilon^2} + \frac{1}{\varepsilon}(\gamma'_{ij}c_j^r + \sigma_i) + {\rm const.} \right],
\eea
where $\Gamma'_i$ are the coefficients of the double pole, and $\gamma'_{ij}$ and $\sigma_i$ parameterize the coefficient of the single pole, which we write in this way to keep the dependence on the $c_i^r$ explicit.  The ${c'_i}^r$ are the remaining finite low energy constants at ${\cal O}(R^3)$, which are undetermined within the effective theory.  In general, they are scale dependent.  A linear combination of a subset of the coefficients $\Gamma'_i$, and separately the $\gamma'_{ij}$ and $\sigma_i$, could be determined by a complete next-to-next-to-leading order (two-loop calculation) of the curvature correlation function, where the full cancellation of single and double poles is enforced.  
We therefore expect the single pole contributions proportional to the $c_i^r$ coming from the single insertions of the $c'_i$ and the double insertions of the $c_i$ to cancel the logarithmic divergences of the one-loop insertions of the $\sqrt{-g}R^2$, $\sqrt{-g}C^2$, and $\sqrt{-g}G$ operators. (In pure gravity, these one-loop operator insertions happen to vanish for our correlators, though this is no longer true for the $\sqrt{-g}R^2$ operator when scalar fields are included.)  It follows that the single $1/\varepsilon$ poles proportional to the $c_i^r$ are accompanied by logarithms proportional to $c_i^r$, allowing us to use the terms proportional to $c_i^r/\varepsilon$ at tree-level to infer the values of the one-loop logarithms proportional to $c_i^r$.  

To see how this works in detail, consider the total tree-level contribution at ${\cal O}(R^3)$ to the curvature correlation function, obtained by adding Eqs.~(\ref{eq:Rtree_single}) and (\ref{eq:Rtree_double}),
\bea\label{eq:Rtree_total}  i A_{\cal R}^{p^6, {\rm tree-level}} = -\frac{3i}{2}(3c'_1 + c'_2 + 9 c_1^2)\kappa^6 q^6.
\eea
Each counterterm contribution here contains dependence on $c_i^r$ proportional to a single pole only, thus fixing the dependence on $c_i^r$ proportional to logarithms of the external momentum arising from one-loop insertions of the ${\cal O}(R^2)$ operators.  Since the coefficients of the counterterm divergences are universal, they are the same for the volume correlation function.  Comparing Eq.~(\ref{eq:Rtree_total}) to the analogous expression for the volume correlator,
\bea \label{eq:Gtree_total} i A_{\cal G}^{p^6, {\rm tree-level}} = -\frac{3i}{2}(3c'_1 + c'_2 + 9 c_1^2)\kappa^6 q^2,
\eea
we see that the one-loop logarithms proportional to the $c_i^r$ in the curvature correlator must equal those of the volume correlator multiplied by a factor of $q^4$.  In pure gravity, this means that the (non-evanescent) contributions $i A^{{\rm one-loop},R^2}_{\cal G}$, $i A^{{\rm one-loop},C^2}_{\cal G}$, and $i A^{{\rm one-loop},G}_{\cal G}$ to the volume correlator must vanish, since they also vanish for the curvature correlator.  

These results show that there are no new low energy constants that contribute at NNLO to the curvature and volume correlation functions in pure gravity after neglecting contact terms, so we expect the effective theory prediction to be universal through this order.  This result could be obtained by evaluating the two-loop diagrams coming from double insertions of the Einstein-Hilbert action (and the full set of one-loop evanescent contributions), the calculation of which is beyond the scope of this work.

\subsection{Adding scalar fields}

New low energy constants do appear at NNLO in our correlation functions when we include one or more minimally coupled scalar fields, and we turn our attention to that case in this subsection.  

The diagram with an ${\cal O}(R^2)$ operator insertion appearing together with a scalar loop for the curvature correlation function is
\bea \label{eq:RR_diagramPhiR2}  \begin{tikzpicture}[baseline=(b.base)]
    		\begin{feynman}
    			\vertex [dot] (v1) {};
				\vertex at ($(v1) + (0.65cm, 0)$) (v3);
                    \vertex at ($(v1) + (1.65cm, 0)$) (v4);
                    \vertex [square dot] at ($(v1) + (2.33cm, 0)$) (v5) {};
				\vertex [dot] at ($(v1) + (3cm, 0)$) (v2) {};
    			\diagram*{
                        (v1) --[boson, momentum = $q$] (v3),
    				     (v4)  --[half left, momentum = $\ell$] (v3)
                              --[half left, momentum = $\ell + q$] (v4) 
                             --[boson, momentum = $q$] (v5) 
                             --[boson, momentum = $q$] (v2)
    			};
    		\end{feynman}
    	\end{tikzpicture}	  = N_s E_h^{\mu \nu}(q)\Delta_{\mu \nu \eta \lambda}(q) \int \frac{d^d \ell}{(2\pi)^d} \Bigg[
                V_{\phi^2 h}^{\eta \lambda}(\ell+q,-\ell)D(\ell+q)
                D(\ell) V_{\phi^2 h}^{\rho \sigma}(-\ell-q,\ell) \Bigg]
              \nonumber   \\
                \times\Delta_{\rho \sigma \alpha \beta}(q) V_{h^2,(R^2,C^2,G)}^{\alpha\beta\delta\xi}(q,q)\Delta_{\delta \xi \varepsilon \gamma}(q) E_h^{\varepsilon \gamma}(q), \ \ \ \ \ \ \ \ \ 
\eea
which leads to 
\bea \label{eq:oneloopPhiR2} i A_{\cal R}^{{\rm one-loop},R^2,\phi} = -\frac{3\kappa^6c_1}{16}N_s q^6 B_0\big(q^2,0,0\big),
\eea
when the inserted operator is $\sqrt{-g}R^2$ and to
\bea \label{eq:oneloopPhiC2} i A_{\cal R}^{{\rm one-loop},C^2,\phi} = 0,
\eea
when the inserted operator is $\sqrt{-g}C^2$.  The insertion of the Gauss-Bonnet term also vanishes for this diagram,
\bea \label{eq:oneloopPhiG}  i A_{\cal R}^{{\rm one-loop}, G,\phi} = 0.
\eea

To the same order, we must also consider the one-loop insertions of the ${\cal O}(p^4)$ scalar operators of Eq.~(\ref{eq:lagrangianOp4Oh}).  These insertions lead to the diagrams
\bea \label{eq:RR_diagramPhi_s1}  \begin{tikzpicture}[baseline=(b.base)]
    		\begin{feynman}
    			\vertex [dot] (v1) {};
				\vertex at ($(v1) + (1.05cm, 0)$) (v3);
                \vertex [square dot] at ($(v1) + (1.5cm, 0.45cm)$) (v5) {};
                    \vertex at ($(v1) + (1.95cm, 0)$) (v4);
				\vertex [dot] at ($(v1) + (3cm, 0)$) (v2) {};
    			\diagram*{
                        (v1) --[boson, momentum' = $q$] (v3),
    				     (v3)  --[quarter left, momentum = $\ell+q$] (v5)
                              --[quarter left, momentum = $\ell+q$] (v4)
                              --[half left, momentum = $\ell$] (v3), 
                           (v4)  --[boson, momentum' = $q$] (v2) 
    			};
    		\end{feynman}
    	\end{tikzpicture}	  = N_s E_h^{\mu \nu}(q)\Delta_{\mu \nu \eta \lambda}(q) \int \frac{d^d \ell}{(2\pi)^d} \Bigg[
                V_{\phi^2 h}^{\eta \lambda}(\ell+q,-\ell)
                D(\ell+q)V_{\phi^2,s_1}(\ell+q,\ell+q)\nonumber   \\
                \times D(\ell+q)D(\ell)  V_{\phi^2 h}^{\rho \sigma}(-\ell-q,\ell) \Bigg]
              \Delta_{\rho \sigma \varepsilon \gamma}(q) E_h^{\varepsilon \gamma}(q), \ \ \ \ \ \ \ \ \ 
\eea
\bea \label{eq:RR_diagramPhiVert}  \begin{tikzpicture}[baseline=(b.base)]
    		\begin{feynman}
    			\vertex [dot] (v1) {};
				\vertex at ($(v1) + (1cm, 0)$) (v3);
                    \vertex [square dot] at ($(v1) + (2cm, 0)$) (v4) {};
				\vertex [dot] at ($(v1) + (3cm, 0)$) (v2) {};
    			\diagram*{
                        (v1) --[boson, momentum = $q$] (v3),
    				     (v4)  --[half left, momentum = $\ell$] (v3)
                              --[half left, momentum = $\ell + q$] (v4) 
                             --[boson, momentum = $q$] (v2) 
    			};
    		\end{feynman}
    	\end{tikzpicture}	  = N_s E_h^{\mu \nu}(q)\Delta_{\mu \nu \eta \lambda}(q) \int \frac{d^d \ell}{(2\pi)^d} \Bigg[
                V_{\phi^2 h}^{\eta \lambda}(\ell+q,-\ell)D(\ell+q)
                D(\ell) V_{\phi^2 h,p^4}^{\rho \sigma}(-\ell-q,\ell) \Bigg]
              \nonumber   \\
                \times\Delta_{\rho \sigma \varepsilon \gamma}(q) E_h^{\varepsilon \gamma}(q), \ \ \ \ \ \ \ \ \ 
\eea
which result in the contribution to the curvature correlation function
\bea\label{eq:oneloopPhip4}  i A_{\cal R}^{{\rm one-loop},\phi^2 h, p^4} = -\frac{\kappa^6}{16}(3s_2+s_3)N_s q^6 B_0\big(q^2,0,0\big).
\eea
%
Summing the results of Eqs.~(\ref{eq:oneloopPhiR2}), (\ref{eq:oneloopPhiC2}), (\ref{eq:oneloopPhiG}), and (\ref{eq:oneloopPhip4}), and substituting the expression for the Passarino-Veltman $B_0$ integral, we find
\bea\label{eq:APhip4} i A_{\cal R}^{\phi, p^4} = \frac{i N_s \kappa^6}{256 \pi^2}(3c_1 + 3s_2 + s_3)q^6 \ln(-q^2)+ {\rm local \ terms},
\eea
where the expression ``local terms'' represents the analytic terms proportional to $q^6$. Upon Fourier transforming to position space, the local terms lead to (derivatives) of delta functions and can be ignored for our purposes.  The Fourier transform to position space of the first term in Eq.~(\ref{eq:APhip4}) can be obtained from the result of Appendix \ref{App:Fourier}, and yields
\bea {\cal F}\Bigg(i A_{\cal R}^{\phi, p^4}\Bigg) = -\frac{108 N_s \kappa^6}{\pi^4 x^{10}}\Bigg(c_1 + s_2 +\frac{1}{3}s_3\Bigg).
\eea
The analytic continuation to Euclidean signature leads to
\bea {\cal F}\Bigg(i A_{\cal R}^{\phi, p^4}\Bigg) \rightarrow \frac{108 N_s \kappa^6}{\pi^4 x_E^{10}}\Bigg(c_1 + s_2 +\frac{1}{3}s_3\Bigg) = \frac{3,538,944 N_s G^3}{\pi x_E^{10}}\Bigg(c_1 + s_2 +\frac{1}{3}s_3 \Bigg),
\eea
where in the second expression on the right we rewrite our result in terms of Newton's constant.  Note that the numerical coefficient is more in line with what one expects from a perturbation series when expressed in terms of $\kappa$, while a rather large coefficient results from the factor of $(32\pi)^3$ needed to convert $\kappa^6$ to $G^3$.

%
%

A similar calculation of the ${\cal O}(p^4)$ scalar contribution to the volume correlation function leads to
\bea\label{eq:AvolPhip4} i A_{\cal G}^{\phi, p^4} = \frac{i N_s \kappa^6}{256 \pi^2}(3c_1 + 3s_2 + s_3)q^2 \ln(-q^2)+ {\rm local \ terms},
\eea
where a comparison to Eq.~(\ref{eq:APhip4}) shows that it differs from the result of the curvature correlation function by the usual factor of $q^4$.  Since there are no tree-level diagrams for our correlation functions that involve scalar fields, we expect the derivation in Sect.~\ref{sec:NNLOargument} relating curvature and volume correlators to apply unchanged to the case with scalar fields included, as confirmed here by explicit calculation.  

Taking the Fourier transform of Eq.~(\ref{eq:AvolPhip4}), we find
\bea {\cal F}\Bigg(i A_{\cal G}^{\phi, p^4}\Bigg) = -\frac{3 N_s \kappa^6}{32\pi^4 x^{6}}\Bigg(c_1 + s_2 +\frac{1}{3}s_3\Bigg).
\eea
The analytic continuation to Euclidean signature leads to
\bea {\cal F}\Bigg(i A_{\cal G}^{\phi, p^4}\Bigg) \rightarrow \frac{3 N_s \kappa^6}{32\pi^4 x_E^{6}}\Bigg(c_1 + s_2 +\frac{1}{3}s_3\Bigg) = \frac{3072 N_s G^3}{\pi x_E^6}\Bigg(c_1 + s_2 +\frac{1}{3}s_3\Bigg),
\eea
where, once again, the right-most expression is rewritten in terms of Newton's constant.

\section{\label{sec:finalResults} Final results}

Collecting all of the results of this work, as well as that of our earlier calculation in Ref.~\cite{Laiho:2025kse}, we have for the curvature correlation function
\bea {\cal F}(iA_{\cal R})=\frac{768 G^2}{\pi^2 x_E^8}\Bigg(1 + \frac{N_s}{2}\Bigg) + \frac{3,538,944 G^3}{\pi x_E^{10}}\Bigg[\alpha_{\cal R}^{\rm two-loop}
        + N_s\Bigg(c_1+s_2+\frac{1}{3}s_3\Bigg)\Bigg] + {\cal O}(G^4),
\eea
where we have discarded contact terms that vanish away from the origin.  The first term is universal, depending only on Newton's constant and the number of scalar fields appearing in the theory.  The term proportional to $1/x_E^{10}$ contains the first non-universal contributions, depending on unknown low-energy constants of higher derivative operators, including the coefficient of the $\sqrt{-g}R^2$ term.  The quantity $\alpha^{\rm two-loop}_{\cal R}$ represents the two-loop insertions of the Einstein-Hilbert action (and evanescent contributions from one-loop insertions of ${\cal O}(R^2)$ operators), and its determination is beyond the scope of this work.  However, it is a dimensionless number, expected to be of order one.  The large coefficient of the higher order terms results mainly from expressing the result in terms of $G$ instead of $\kappa^2=32 \pi G$.

For the volume correlator we find
\bea \label{eq:VolCorr_final} {\cal F}(iA_{\cal G})=\frac{12 G}{\pi x_E^2} + \frac{4 G^2}{\pi^2 x_E^4}\Bigg(1 + \frac{N_s}{2}\Bigg) + \frac{3072 G^3}{\pi x_E^{6}}\Bigg[\alpha_{\cal G}^{\rm two-loop}
        + N_s\Bigg(c_1+s_2+\frac{1}{3}s_3\Bigg)\Bigg] + {\cal O}(G^4),
\eea
where again we have discarded contact terms that vanish away from the origin.  The quantity $\alpha^{\rm two-loop}_{\cal G}$ represents the two-loop insertions of the Einstein-Hilbert action (and evanescent one-loop insertions of the higher derivative operators), and again its determination is beyond the scope of this work, but we expect it to be an order one number.  Here we see that the two correlation functions are sensitive to the same linear combination of low energy constants at NNLO, ${\cal O}(G^3)$.

We briefly discuss how this result might make contact with lattice calculations.  Here, we have in mind the Euclidean Dynamical Triangulations (EDT) formulation of lattice gravity, where correlation functions are constructed by taking the geodesic distance between source and sink, defined by the minimal number of hops between adjacent simplices needed to traverse the distance. Because the geometry fluctuates, there is no sense in which the source and sink locations are fixed, and the geodesic distance between them is necessarily measured against the fluctuating geometry, as in the relational approach discussed here in Sec.~\ref{sec:CoordCorrect}.  

Preliminary results for the lattice evaluation of the volume correlation function show a power law fall-off of $1/x_E^6$ \cite{Laiho2026Lattice}, which does not agree with the leading order expectation from Eq.~(\ref{eq:VolCorr_final}).  It does, however, agree with the scaling of the first term with non-universal contributions, the ${\cal O}(G^3)$ term.  Given this, we could use the normalization of the lattice correlation function to extract the term in square brackets in Eq.~(\ref{eq:VolCorr_final}), with some assumptions.  We must first assume that the combination of low energy constants appearing in the term in square brackets in Eq.~(\ref{eq:VolCorr_final}) is anomalously large, causing this subleading ${\cal O}(G^3)$ term to dominate over the lower order terms.  In that case the standard effective theory power counting would break down, so that we must also assume that the power law, both exponent and normalization, remain fixed by the lattice calculation at the short distance scales accessible to simulation and that the results can be extrapolated to very large source-sink separation $x_E$.  In that case the powers of $G/x_E^2$ introduced at each higher order can be sufficiently small so as to suppress the higher powers of additional insertions of the new low energy constants that appear in Eq.~(\ref{eq:VolCorr_final}) that will also appear at higher orders in the effective theory expansion.  We then assume that we can extrapolate to a source-sink separation at which the lower order universal corrections dominate and the higher order corrections at ${\cal O}(G^4)$ and beyond are suppressed, but where the normalization of the $1/x_E^6$ term as determined by the lattice is unchanged.  Then Eq.~(\ref{eq:VolCorr_final}) could be used to extract the combination of low energy constants appearing at ${\cal O}(G^3)$ from the normalization of the lattice correlation function.  If we could show that the scalar spectrum constrains the low energy constants $s_2$ and $s_3$ to be small, and if we assume that the coefficient $\alpha^{\rm two-loop}_{\cal G}$ is an ${\cal O}(1)$ number, then the anomalously large contribution would be coming from the $c_1$ term, which is the coefficient of the $\sqrt{-g}R^2$ operator.  In that case, the normalization of the lattice correlation function would fix the coefficient of the $\sqrt{-g}R^2$ term in the low energy effective action.  The emergence of a large, positive value of $c_1$ would be of significant interest, since it might lead to a viable theory of $R^2$ inflation.

If a different, inequivalent lattice formulation were to lead to a result that is compatible with the effective theory having the standard power counting, then these formulae are not sufficient to determine $c_1$, since $c_1$ would then be another ${\cal O}(1)$ parameter.  In that case, a two-loop calculation would be needed to obtain the term $\alpha^{\rm two-loop}_{\cal G}$, and it would not be enough to constrain $s_2$ and $s_3$ to be small.  Rather, they would also need to be obtained from the lattice, by looking at gravitational corrections to scalar particle interactions.  

\section{\label{sec:conclusion} Conclusions}

In this work, we extend our previous calculation in Ref.~\cite{Laiho:2025kse} of curvature and volume correlation functions in the low energy effective theory of gravity to include the effects of adding $N_s$ massless, minimally coupled, real scalar fields.  We also extend that NLO calculation to partial NNLO, including the contributions of all new LECs (beyond Newton's constant) appearing at that order.  We review the relational approach, which provides a systematic method for
computing the coordinate corrections that result from the fluctuation of spacetime, and we show that with these corrections, the results are gauge-invariant, as expected.  As to our main results, we find that in pure gravity, all contributions from new LECs vanish through NNLO, but this is not the case when including minimally coupled scalar fields.  For simplicity's sake, we assume the scalar fields are shift-symmetric.  When including scalar fields, we find that there are contributions at NNLO to our correlation functions from the $\sqrt{-g}R^2$ operator and from shift-symmetric, higher-derivative operators involving scalar fields coupled to gravity.  Given recent preliminary lattice gravity results for correlation functions using the EDT formulation, we show, with some assumptions, how the coefficient of a large $R^2$ coefficient might be determined from numerical lattice data using these results from the effective theory.  This may be of phenomenological relevance if the results from the lattice lead to a viable model of $R^2$ inflation.


\section*{Acknowledgments}
The authors thank Marc Schiffer for valuable discussions.  JL and KR were supported
by the U.S. Department of Energy (DOE), Office of Science, Office of High Energy Physics under Award Number DE-SC0009998.

\appendix

\section{\label{App:PV}Passarino-Veltman Integrals}

Passarino and Veltman showed that all one-loop integrals with various tensor structures can be reduced to scalar integrals \cite{Passarino:1978jh}.  The simplest of the scalar integrals arises from tadpole diagrams, taking the form,
\bea  A_0\big(m^2\big) = \int \frac{d^d k}{(2\pi)^d} \frac{1}{k^2-m^2}.
\eea
This integral leads to a result proportional to $m^2$, so that when we work with only massless particles propagating in loops, the integral vanishes.  For general $m$, it is
\begin{eqn}
			A_0(m^2)
				= \frac{i m^2}{16 \pi^2}
					\Bigg\{ \frac{1}{\varepsilon} -\gamma +\ln{(4\pi)} + 1
						- \ln \Bigg( \frac{m^2}{\mu^2} \Bigg)
						+ {\cal O}(\varepsilon) \Bigg\},
\end{eqn}
where we have assumed $d=4-2\varepsilon$.

Feynman diagrams with two legs within a loop lead to integrals of the form,
\bea  B_0\big(q^2,m_1^2,m_2^2\big) = \int \frac{d^d k}{(2\pi)^d} \frac{1}{\big(k^2-m_1^2\big)\big((k+q)^2-m_2^2\big)},
\eea
which, again assuming $d=4-2\varepsilon$, can be simplified to
\bea B_0\big(q^2,m_1^2,m_2^2\big) = \frac{i}{16\pi^2}\Bigg(\frac{1}{\varepsilon} -\gamma +\ln(4\pi)
                        -\int_0^1 dx \ln\big[x m_1^2 + (1-x)m_2^2 - q^2 x(1-x)\big] \Bigg).
\eea
We are interested in two special cases of this integral, the first with non-zero mass,
\begin{eqn} \label{eq:PV_B0}
			B_0(m^2, 0, m^2)
				&= \frac{i}{16 \pi^2} \Bigg\{ \frac{1}{\varepsilon}-\gamma +\ln{(4\pi)} + 2 - \ln( m^2)  \Bigg\},
\end{eqn}
and the second the massless case with external momentum $q$,
\bea  B_0\big(q^2,0,0\big) = \frac{i}{16\pi^2}\Bigg(\frac{1}{\varepsilon} -\gamma +\ln(4\pi)
                            +2 -\ln\big(-q^2\big) \Bigg).
\eea

Feynman diagrams with three legs in the loop introduce the integral,
\bea  C_0\big(q_1^2,q_2^2,m_1^2,m_2^2,m_3^2\big) = \int \frac{d^d k}{(2\pi)^d}\frac{1}{\big(k^2-m_1^2\big)\big((k+q_1)^2-m_2^2\big)\big((k+q_2)^2-m_3^2\big)},
\eea
and integrals with additional propagators in the loop continue this pattern, with labels $D_0$, $E_0$, etc.  We find results with integrals up to $F_0$ appearing in individual diagrams, though everything beyond $B_0$ ends up canceling in our final results.

\section{\label{App:Fourier} Fourier transforms}

We wish to find the 4-dimensional Fourier transform of $q^{2n}\ln(-q^2)$ for several values of $n$.  We begin by recalling the Fourier transform of $\ln(-q^2)$ derived in Appendix B of Ref.~\cite{Laiho:2025kse},
\bea   {\cal F}\big(\ln(-q^2)\big)  = -\frac{i}{\pi^2 x^4}.
\eea
The Fourier transform ${\cal F} \left(q^2 \ln(-q^2)\right)$ can then be obtained from
\bea \int \frac{d^4 q}{(2\pi)^4} q^2 \ln\big(-q^2 \big) e^{-i q\cdot x} = 
               -\Box\int \frac{d^4 q}{(2\pi)^4} \ln\big(-q^2\big) e^{-i q\cdot x}= -\Box \Bigg( -\frac{i}{\pi^2 x^4}\Bigg).
\eea
Evaluating the covariant Laplacian on the rightmost side of this equation yields
\bea  {\cal F}\big(q^2\ln(-q^2)\big) = \frac{8i}{\pi^2 x^6}.
\eea

Similarly, we can obtain ${\cal F} \left(q^4 \ln(-q^2)\right)$ using
\bea \int \frac{d^4 q}{(2\pi)^4} q^4 \ln\big(-q^2 \big) e^{-i q\cdot x} = 
               \Box^2\int \frac{d^4 q}{(2\pi)^4} \ln\big(-q^2\big) e^{-i q\cdot x}= \Box^2 \Bigg( -\frac{i}{\pi^2 x^4}\Bigg),
\eea
and evaluating the covariant Laplacian on the rightmost side of this equation yields
\bea  {\cal F}\big(q^4\ln(-q^2)\big) = -\frac{192i}{\pi^2 x^8}.
\eea
Finally, we obtain ${\cal F} \left(q^6 \ln(-q^2)\right)$ from
\bea \int \frac{d^4 q}{(2\pi)^4} q^6 \ln\big(-q^2 \big) e^{-i q\cdot x} = 
               -\Box^3\int \frac{d^4 q}{(2\pi)^4} \ln\big(-q^2\big) e^{-i q\cdot x}= -\Box^3 \Bigg( -\frac{i}{\pi^2 x^4}\Bigg),
\eea
and evaluating the covariant Laplacian yields
\bea  {\cal F}\big(q^6\ln(-q^2)\big) = \frac{9216i}{\pi^2 x^{10}}.
\eea
%

\bibliographystyle{apsrev4-1}
\bibliography{refs.bib}

\end{document}